\documentclass[aps,prb,reprint,superscriptaddress]{revtex4-2}

\usepackage{graphicx}
\usepackage{dcolumn}
\usepackage{amsmath}
\usepackage{amssymb}
\usepackage{mathrsfs}
\usepackage[T1]{fontenc}
\usepackage{calligra}
\usepackage{array}
\usepackage{xcolor}
\usepackage{float}
\usepackage{soul}
\usepackage{bm}
\usepackage{braket}

\usepackage[colorlinks=true, linkcolor=blue, urlcolor=blue,citecolor=blue]{hyperref}

\newcommand{\blank}{\vphantom{-}} 

\makeatletter
\DeclareFontFamily{OMX}{MnSymbolE}{}
\DeclareSymbolFont{MnLargeSymbols}{OMX}{MnSymbolE}{m}{n}
\SetSymbolFont{MnLargeSymbols}{bold}{OMX}{MnSymbolE}{b}{n}
\DeclareFontShape{OMX}{MnSymbolE}{m}{n}{
    <-6>  MnSymbolE5
   <6-7>  MnSymbolE6
   <7-8>  MnSymbolE7
   <8-9>  MnSymbolE8
   <9-10> MnSymbolE9
  <10-12> MnSymbolE10
  <12->   MnSymbolE12
}{}
\DeclareFontShape{OMX}{MnSymbolE}{b}{n}{
    <-6>  MnSymbolE-Bold5
   <6-7>  MnSymbolE-Bold6
   <7-8>  MnSymbolE-Bold7
   <8-9>  MnSymbolE-Bold8
   <9-10> MnSymbolE-Bold9
  <10-12> MnSymbolE-Bold10
  <12->   MnSymbolE-Bold12
}{}

\let\llangle\@undefined
\let\rrangle\@undefined
\DeclareMathDelimiter{\llangle}{\mathopen}%
                     {MnLargeSymbols}{'164}{MnLargeSymbols}{'164}
\DeclareMathDelimiter{\rrangle}{\mathclose}%
                     {MnLargeSymbols}{'171}{MnLargeSymbols}{'171}
\makeatother

\hypersetup{colorlinks,linkcolor=blue,citecolor=blue,urlcolor=blue}

\allowdisplaybreaks

\begin{document}

\title{Theory of the Electronic Structure of Proximitized Bilayer Graphene Quantum Dots:  Continuum and Atomistic Approaches}

\author{David T. S. Perkins}
\thanks{These authors contributed equally to this work.}
\affiliation{Department of Physics and Centre for the Science of Materials, Loughborough University, Loughborough LE11 3TU, United Kingdom}
\affiliation{School of Physics, Engineering and Technology and York Centre for Quantum Technologies, University of York, YO10 5DD, York, United Kingdom}

\author{Ivan Verstraeten}
\thanks{These authors contributed equally to this work.}
\affiliation{Department of Physics, University of Antwerp, Groenenborgerlaan 171, B-2020 Antwerpen, Belgium}
\affiliation{\textit{NANOlight Center of Excellence, University of Antwerp, Antwerp, Belgium}}

\author{Bert Jorissen}
\affiliation{Department of Physics, University of Antwerp, Groenenborgerlaan 171, B-2020 Antwerpen, Belgium}
\affiliation{\textit{NANOlight Center of Excellence, University of Antwerp, Antwerp, Belgium}}

\author{Lucian Covaci}
\affiliation{Department of Physics, University of Antwerp, Groenenborgerlaan 171, B-2020 Antwerpen, Belgium}
\affiliation{\textit{NANOlight Center of Excellence, University of Antwerp, Antwerp, Belgium}}

\author{Aires Ferreira}
\email[]{aires.ferreira@york.ac.uk}
\affiliation{School of Physics, Engineering and Technology and York Centre for Quantum Technologies, University of York, YO10 5DD, York, United Kingdom}

\date{}

\begin{abstract}
    Gate-defined bilayer graphene quantum dots (BLG QDs) have emerged as a promising platform for  condensed matter and quantum science research, yet a quantitative theoretical agreement between continuum and atomistic descriptions of their single-particle electronic-level structure  has remained elusive. Here, we demonstrate excellent agreement between the predictions of minimum  continuum and tight-binding models of gate-defined BLG QDs proximitized by an atomically thin semiconductor. The bound states are found analytically using an infinite mass boundary condition, while lattice-based simulations give us access to the fine details of level spectra of BLG QD models with realistic confinement potentials. These  approaches are found to agree  well across a wide range of QD sizes, external electromagnetic fields and proximity-induced spin-orbit couplings. As an application, we compute valley $g$-factors and demonstrate that the interplay between spin-orbit coupling, interlayer potential and magnetic field enables the precise engineering of level crossings, degeneracies and ground state quantum numbers. Our results complement previous theoretical studies and highlight the potential of QDs formed in BLG-based van der Waals heterostructures for quantum science applications. The atomistic tight-binding framework developed here is of utility for realistic studies of BLG-based QDs and, thus, may be useful for guiding future developments in the field.
\end{abstract}

\maketitle


    \section{Introduction}
    The study of  quantum dot systems is a burgeoning field of condensed matter physics \cite{Hanson2007,Burkard_review_23}, made richer by the recent demonstrations of quantum-confined structures in bilayer graphene (BLG) that may pave the way for new quantum devices and technologies harnessing the unique properties of two-dimensional materials \cite{Geim2013,Allen2012,Fiori2014,Kurzmann2019a,Eich2018,Kurzmann2019b,Banszerus2020,Banszerus2021,Kurzmann2021,Banszerus2022,Gachter2022,Banszerus2023,Garreis2024,Adam2025,Denisov2025,Jing_2025}.

     It was realized as early as 2007 that electrically biased Bernal-stacked BLG, with its quintessential gate-tunable band gap  \cite{McCann2006,Castro2007,Oostinga2008,Mak2009,Zhang2009}, offers promising avenues for quantum dot (QD) research \cite{Pereira2007}. Initial theoretical work predicted that electrostatic confinement  in BLG can be achieved seamlessly using external perpendicular electric fields to create gapped regions, enabling the formation of bound states \cite{Pereira2007,Pereira2009,Recher2009}. This early work also concluded that single-particle states in BLG nanostructures exhibit strong orbital splitting in the presence of a perpendicular magnetic field \cite{Pereira2009,Recher2009} (i.e. a valley analogue of the Zeeman effect), later understood as a manifestation of BLG's topological orbital moment \cite{Knothe2018,Knothe2020,Moulsdale2020}. 
    
    In recent years, the experimental efforts to realize BLG QDs in the single-electron regime have come to fruition \cite{Eich2018,Kurzmann2019b,Banszerus2020,Banszerus2021,Kurzmann2021,Kurzmann2019a,Banszerus2022,Gachter2022,Banszerus2023,Garreis2024,Adam2025,Denisov2025,Jing_2025}, aided by key technical advances, including the use of graphite back gates to mitigate disorder effects \cite{Li2017,Zibrov2017,Overweg2018}. These investigations provide access to the fine details of the single-particle spectrum  and find excellent agreement with theory. In zero field, the low-energy spectrum of single particle states consists of two Kramer's pairs, $\{|K,\uparrow\rangle, |K^\prime,\downarrow\rangle\}$ and $\{|K,\downarrow\rangle, |K^\prime,\uparrow\rangle\}$,  split by a small intrinsic spin-orbit gap, $\Delta_{\text{int.}}$, of the order of 0.1 meV (here, $K$ and $K^\prime$ denote corners of the Brillouin zone where the two inequivalent valleys reside and $\uparrow,\downarrow$ are spin states). Of particular relevance is the observation of direct signatures of valley-Zeeman splitting of the Kramer's pairs \cite{Eich2018,Banszerus2020}, and its high resolution detection on par with BLG's intrinsic spin-orbit gap   \cite{Banszerus2021,Kurzmann2021,Banszerus2022}. This lifting of orbital degeneracy   is an important requirement for the realization of semiconductor qubits, and benefits from  gate-tunable valley $g$-factors in the range $10-80$ \cite{Tong2021}. Interesting recent developments along these lines include the study of the spin relaxation rate in a single-electron BLG QD using pulsed-gate spectroscopy in Ref. \cite{Banszerus2022}, where a $T_1$ spin relaxation time of 0.2 ms in a 1.9 T magnetic field was measured (meanwhile, valley singlets and triplets with lifetimes exceeding 0.5 s in a double BLG QD set up have been reported \cite{Garreis2024}). The long spin relaxation time $T_1$ indicates that high-quality BLG QDs may host a spin qubit amenable to  microwave control, provided that spin decoherence effects can be made sufficiently small \cite{Onizhuk2025}.

    \begin{figure*}
        \centering
        \includegraphics[width=\linewidth]{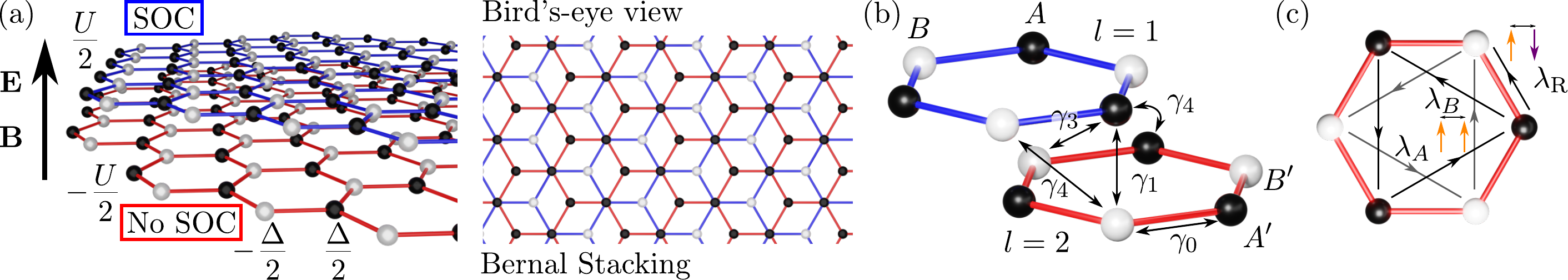}
       \caption{\textbf{(a):} Bernal-stacked BLG with a layer-symmetric mass term ($\Delta$) and an interlayer potential ($U$) due to the application of an out-of-plane electric field. Proximitization will be added to the top (blue) layer, above which a semiconducting TMD is located (not shown). \textbf{(b):} Isolated unit cell with all spin-independent hopping amplitudes highlighted. \textbf{(c):} Visualization of the SOC processes allowed in a $C_{3v}$ system due to the TMD. Kane-Mele occurs in BLG naturally, $\lambda_{\text{KM}}=(\lambda_{A}+\lambda_{B})/2$, while spin-valley SOC arises due to a sublattice imbalance between next-nearest-neighbor spin-conserving hoppings, $\lambda_{\text{sv}}=(\lambda_{A}-\lambda_{B})/2$. Finally, the breaking of horizontal mirror plane symmetry allows for a nearest-neighbor spin-flip hopping (Rashba SOC).}
    \label{Fig:Schematic_Bernal_Stacked_BLG}
    \end{figure*}
    
    Presently, the theoretical study of gate-defined BLG QDs continues to attract significant interest stimulated by progress on the experimental front. Recent works have explored the impact of mini-valley effects on single- and two-electron states \cite{Knothe2020}, the accuracy of simplified approximate equations in the description of single-particle energy levels \cite{Giavaras2025}, the use of optimization algorithms to extract Hamiltonian parameters from experimental data \cite{Bucko2023}, and the modeling of  spin relaxation rates \cite{Wang2025}. So far, the quantitative understanding of the single-particle properties of gate-defined BLG QDs has been supported by calculations carried out for continuum models 
    \cite{Pereira2007,Pereira2009,Recher2009}, with a considerable lack of atomistic studies \cite{daCosta2014}. Meanwhile, experimental advances have demonstrated the first controlled studies of proximity-induced spin-orbit coupling (SOC) in QDs formed in van der Waals heterostructures of BLG and a semiconducting transition metal dichalcogenide (TMD) \cite{Dulisch2025,Gerber2025}, which are beyond the scope of previous theoretical work. The proximity effect from the TMD was shown to significantly enhance the spin-orbit splitting of the BLG QD single-particle states \cite{Dulisch2025,Gerber2025}, exactly as previously established for bulk BLG and single-layer graphene \cite{Wang2019,Rao2023,Sun2023}, thus calling for further theoretical work. 
    
    The present work addresses this knowledge gap by providing a pair of detailed real-space models that accurately capture the essence of bound electronic states in a gate-defined \textit{proximitized} BLG QD. Our results show excellent agreement between the tight-binding and continuum calculations, with both approaches yielding identical enhancement of spin and valley splittings due to simultaneous presence of proximity-induced SOC  and large Berry curvature-driven valley $g$-factors. One of our main findings is that the energy levels of BLG QDs are highly tunable through a plethora of microscopic parameters that can be accessed and controlled experimentally -- interlayer potential via out-of-plane electric fields; orbital and spin splitting via magnetic fields; SOC via twisting between the TMD and BLG; and QD size and shape defined by electrostatic gating -- making them ideal platforms for bespoke qubit creation \cite{accompanying_paper}. Crucial to these insights is (i) the use of accurate 8-band Hamiltonians; (ii) a careful treatment of boundary conditions; and (iii) the use of large computational domains to describe QDs of realistic dimensions where valley remains a good quantum number. Last but not least, our numerical tight-binding implementation allows us, for the first time to our knowledge, to see a quantitative agreement with continuum calculations in a BLG QD and can be easily generalized to include disorder and symmetry-breaking effects, which are ubiquitous in experiments.

    We structure this paper as follows: Section \ref{Model_sec} introduces the tight-binding Hamiltonian describing a gate-confined BLG QD with the full range of proximity-induced effects and electromagnetic couplings of interest. We further provide a detailed minimal continuum model engendered by an infinite mass boundary condition that is sufficient to capture the  low-energy behavior of the QD energy levels and their dependence upon electromagnetic fields and SOC in regimes of strong confinement. Some fine details of the level spectra evolution caused by intervalley scattering and the distinction between weakly and strongly bounded QD regimes also discussed. Section \ref{Results_sec} presents the evolution of the BLG QD energy levels with respect to magnetic field, spin-valley SOC, and interlayer potential, while comparing the tight-binding and continuum results. We provide our concluding remarks in Section \ref{Conclusions_sec}.
    
    \section{Models} \label{Model_sec}
    
    We consider non-interacting electrons hopping on the $\pi$-bonds of a bilayer honeycomb lattice with Bernal stacking as depicted in Figure \ref{Fig:Schematic_Bernal_Stacked_BLG}. 
    In order to calculate the single-particle spectrum of the proximitized BLG QD system, we will make use of two models: a tight-binding model that is amenable to exact numerical calculations, and a minimal yet insightful low-energy continuum model that allows for a semi-analytical treatment. The proximity effect from the adjacent TMD layer leads to a significant enhancement of SOC experienced by low-energy carriers and induces otherwise forbidden spin-orbit interactions due to the breaking of point group symmetries. The total BLG/TMD QD Hamiltonian is
    \begin{equation}
        H=H_{\textrm{BLG}}+H_{\textrm{SOC}}+H_{\text{EM}}+V_{\text{C}}\,, 
        \label{eq:1-totalHamiltonian}
    \end{equation}
    which consists of the bare BLG part, the proximity-SOC term,  the electromagnetic interaction piece associated with externally applied electric and magnetic fields, and the confinement potential. It is important to note that  $H_{\textrm{BLG}}$ (which we called the bare Hamiltonian) must be understood as the renormalized  BLG Hamiltonian, containing the effective on-site energies and hoppings appropriate to the heterostructure. Furthermore, in actual devices \cite{Gerber2025,Dulisch2025}, the BLG/TMD heterostructure is encapsulated with a hexagonal boron nitride (hBN) layer to reduce the impact of remote charged impurities and other disorder sources. When BLG and hBN are aligned, this produces a moiré superlattice effect which manifests as a staggered potential on the  graphene layer lying next to hBN, i.e. a mass term, typically on the order of 10 meV \cite{Giovannetti_2007,Moon_2014,Jung_2015,Yankowitz_2019,Zollner2023}. The implication of this to the QD electronic structure is an interesting question \cite{accompanying_paper}, but is beyond the scope of the current work. From a technical viewpoint, the concept of a (layer-symmetric) staggered potential is nevertheless useful to model the low-energy states of an electrostatically defined BLG QD, as discussed below.

    A relative rotation angle between the BLG and TMD crystal axes modulates the proximity-induced SOC \cite{Li2019,David2019,Perkins2024b}, and thus provides a knob to tune the behavior of a proximitized BLG QD (see Sec. \ref{Results_sec}). For example, quasiparticle interference imaging has revealed that the Rashba SOC induced on graphene by a semiconducting TMD (WSe$_2$) can be tuned by more than a factor of 2 through twisting \cite{Sun2023}. The highest Rashba SOC reported in Ref. \cite{Sun2023} is about 16 meV for a $ 30^{\circ}$ twist. The spin-valley SOC is also greatly enhanced by proximitization, reaching 3 meV for a $18^\circ$ twist. By comparison the intrinsic (Kane-Mele) SOC in graphene is only $0.04$ meV \cite{Sichau_2019}. These findings agree well with the average SOC measured via ballistic transport spectroscopy in Ref. \cite{Rao2023} ($\lambda_{\text{SOC}}=\sqrt{\lambda_\text{R}^2+\lambda_\text{sv}^2}\approx 12.5$ meV, also for graphene-on-WSe$_2$). This same picture should hold in BLG/TMD, since both systems share the same SOC enhancement mechanism. In fact, very recent magneto-transport spectroscopy studies in BLG/WSe$_2$ QDs find a $\lambda_{\text{sv}}$ of around 1 meV \cite{Dulisch2025,Gerber2025}. This compares well with earlier quantum Hall measurements on BLG/WSe$_2$ flakes, which found $\lambda_R\approx 15$ meV and $\lambda_{\text{sv}}\approx 2$ meV \cite{Wang2019}.
    
    The experimental findings outlined above will inform our choice of SOC energy scales in $H_{\text{SOC}}$ to lay the basis for a predictive theory. In what follows, we describe the tight-binding and continuum models in detail. 
     
    \subsection{Tight-Binding Hamiltonian}\label{Tight-binding Hamil_sub_sec}

    Real-space tight-binding models are particularly suited to BLG as they provide an accurate description of the electronic structure \cite{mccann_electronic_2013} and have the advantage that they can be easily generalized to include effects that break lattice translation and point group symmetries.
    
    \subsubsection{The bare BLG Hamiltonian}
        
    The simplest meaningful Bernal-stacked BLG Hamiltonian takes into account the \textit{nearest-neighbor} intra- and interlayer hoppings. It reads
    \begin{equation}
    \begin{split}
     H_{\text{BLG}}=-\gamma_{0}\sum_{\langle i,j\rangle}\sum_{l,s}a_{ils}^{\dagger}b_{jls}+\gamma_{1}\sum_{i,s}a_{i1s}^{\dagger}b_{i2s}+\text{h.c.},
    \end{split}
    \label{eq:bareBLGHamiltonian_TB}
    \end{equation}
    where $a_{ils}^{\blank}$ ($a_{ils}^{\dagger})$ is the annihilation (creation) operator for an electron with spin $s\in\{\uparrow, \downarrow\}$ on the $A$ sublattice in layer $l\in\{1, 2\}$ ($1$: top; $2$: bottom) of the $i^{\text{th}}$ four-atom unit cell containing the $(A, B, A', B')$ sites; likewise, $b_{ils}^{\blank}$ and $b_{ils}^{\dagger}$ do the same but for the $B$ sublattice instead. Additionally, $\langle i,j\rangle$ indicates nearest-neighbor atomic sites and the parameters $\gamma_0$ and $\gamma_1$ represent nearest-neighbor intra- and interlayer hopping amplitudes, respectively. For the purpose of this study, we use $\gamma_{0} = 3.1$ eV and $\gamma_{1} = 0.4$ eV, consistent with those of Ref. \cite{mccann_electronic_2013}. We note that an accurate description of the electronic structure necessitates the introduction of next-nearest-neighbor interlayer terms, so-called ``\textit{skew hoppings}'' [see Fig. \ref{Fig:Schematic_Bernal_Stacked_BLG}(b)], which act as important sources of low-energy trigonal warping and particle-hole asymmetry in the bulk band structure of pristine BLG. In particular, $\gamma_{3}$ greatly renormalizes the energy levels for larger circular QD geometries (with a radius $\gtrsim  40$ nm), though we find that the degree of impact is much lower for (more realistic) rectangular QD confinement geometries. We provide a quantitative analysis of the effect of skew hoppings in an accompanying paper \cite{accompanying_paper}. To facilitate the comparison against the analytic continuum model presented in Sec. \ref{Sec_Cont_Ham}, we focus on the minimal description provided by Eq. (\ref{eq:bareBLGHamiltonian_TB}) for the spin-independent, zero-field contribution to the Hamiltonian for the remainder of this work.

    \subsubsection{Proximity-induced spin-orbit interactions}
    
    In this section, we outline how to include proximity-induced SOC in our model. First, as discussed earlier, in BLG/TMD heterostructures the SOC on the proximitized (top) layer is enhanced by up to two orders of magnitude relative to the pristine system. On the other hand, the SOC on the bottom layer remains very close to its bare value and thus plays a secondary role in the QD physics of interest here. Second, and more importantly, the proximity effect gives way to a pronounced sublattice-resolved SOC, as illustrated in Fig. \ref{Fig:Schematic_Bernal_Stacked_BLG} (c). This results from the breaking of the $A$-$B$ sublattice symmetry on the proximitized graphene layer, which not only generates a small staggered potential \cite{Gmitra_16}, but also sublattice-dependent SOC consistent with the nominal $C_{3v}$ point group of Bernal-stacked BLG/TMD. Furthermore, for non-trivial rotation angles between the BLG and TMD layers, the vertical mirror plane symmetries are broken and the proximity-induced SOC becomes strongly dependent on the twist angle \cite{perkins_spintronics_2023}.  We relegate a detailed discussion of such twisting effects to Sec. \ref{Results_sec}. 
    
    To account for proximity-induced SOC in a BLG QD, we consider the leading-order  $C_{3v}$-invariant SOC Hamiltonian, $H_{\text{SOC}}=H_{\text{int}}+H_{\text{R}}$ \cite{Konschuh_2012,perkins_spintronics_2023}, where 
    \begin{equation}
        H_{\text{int}} = \frac{i}{3\sqrt{3}} \sum_{\substack{\langle\!\langle i,j \rangle\!\rangle,l, \\ \chi \in \{a,b\}}} \nu_{ij}^{\blank} \lambda_{\chi, l}^{\blank} \ \chi_{il}^{\dagger} s_z \chi_{jl}^{\blank},
        \label{eq:IntrinsicSOC}
    \end{equation}
    is the intrinsic-like SOC Hamiltonian with $\langle\!\langle i,j \rangle\!\rangle$ indicating next-nearest-neighbor atomic sites, and
    \begin{equation}
        H_{\text{R}} = \frac{2i}{3} \sum_{\substack{\langle i,j \rangle, l, \! \\ \chi\neq\eta}} \lambda_{\text{R}, l}^{\blank} \chi_{il}^{\dagger} \left(\bm{s} \times \bm{d}_{ij}^{\blank}\right)_{z}^{\blank} \eta_{jl}^{\blank},
        \label{eq:RashbaSOC}
    \end{equation}
    is the Rashba SOC term due to the interfacial breaking of the horizontal mirror plane symmetry ($z\rightarrow-z$). Corrections to $H_{\text{SOC}}$ (which technically arise from next-nearest-neighbor intralayer and interlayer spin-flip hoppings \cite{Konschuh_2012,perkins_spintronics_2023}) play a secondary role at low energies, justifying our SOC model. In Eq. (\ref{eq:IntrinsicSOC}), $\chi_{il} = (\chi_{il\uparrow}, \ \chi_{il\downarrow})^{\text{T}}$, with $\chi={a,b}$, $\lambda_{\chi, l}$ are the sublattice resolved SOCs for layer $l$, $\nu_{ij} = \pm 1$ distinguishes between clockwise ($+$) and anti-clockwise ($-$) hopping, and $s_z$ is the $z$-Pauli matrix acting on the spin degree of freedom. There are two types of SOC that emerge from $H_{\text{int}}$: Kane-Mele type, $\lambda_{\text{KM}, l} = (\lambda_{A, l} + \lambda_{B, l}) / 2$; and spin-valley type, $\lambda_{\text{sv}, l} = (\lambda_{A, l} - \lambda_{B, l}) / 2$, where we distinguish between the strength of these SOCs in the two layers by sub-indexing the parameters with $l$. In Eq. (\ref{eq:RashbaSOC}), $\lambda_{\text{R},l}$ is the layer dependent Rashba coupling strength, $\bm{s}$ is the vector of spin Pauli matrices, $\bm{d}_{ij}$ is the unit vector along the line segment connecting the sublattice $\eta_l$-site in unit cell $j$ to the sublattice $\chi_l$-site in unit cell $i$. 
    
    Given we will focus on the top layer as the only proximitized layer, we shall take $\lambda_{\text{sv}, 1} \equiv \lambda_{\text{sv}}$, $\lambda_{\text{sv}, 2} = 0$, $\lambda_{\text{R},1} \equiv \lambda_{\text{R}}$ and $\lambda_{\text{R},2} = 0$ hereafter. We further note that the intrinsic Kane-Mele SOC is not significantly changed from its small bare value ($\lambda_{\text{KM}}\approx 40\,\mu$eV \cite{Sichau_2019,Banszerus2021,Kurzmann2021}) upon proximitization \cite{Gmitra_16,Rao2023,Sun2023}. Due to the smallness of Kane-Mele SOC we do not expect it to play a significant role in proximitized BLG QDs, and thus we also set $\lambda_{\text{KM}}=0$ in both layers. This assumption is validated in Ref. \cite{accompanying_paper}.
    
    \subsubsection{Tunable external fields}
    
    External fields provide important knobs for manipulating the electronic structure of BLG QDs \cite{Pereira2007,Pereira2009,Recher2009}. In our model, $H_{\text{EM}}$, contains the effects of homogeneous electric and magnetic fields applied perpendicularly to the BLG heterostructure. To model the application of an external perpendicular magnetic field $\mathbf{B} = (0 , 0, B_{z})^{\text{T}}$, we employ the Peierls substitution \cite{peierls_zur_1933} in \textit{all} hoppings $t_{nm}$ between sites $n$ and $m$:
    \begin{equation}
      t_{nm}^{\blank} \rightarrow t_{nm}'=t_{nm}\,\text{exp}\left(-i\,\frac{2\pi}{\phi_{0}}\int_{\mathbf{r_{n}}}^{\mathbf{r_{m}}}d\mathbf{r}\cdot\mathbf{A}(\mathbf{r})\right),
    \end{equation}
    where $\mathbf{A}=\frac{1}{2}(\mathbf{B}\times\mathbf{r})$ is the magnetic vector potential and $\phi_0$ is the magnetic flux quantum. With this in mind, the $H_{\text{EM}}$ piece can be written as 
    \begin{equation}
        H_{\text{EM}} =  H_U + H_{Z},
            \label{eq:H_EM_tight_binding}
    \end{equation}
    where the first term, $H_U$, describes the change to on-site energies on the bilayer, $\pm U/2$, arising through the external electric field:
    \begin{equation}
        H_{U}^{\blank} = \\ \frac{U}{2} \sum_{i,s,\chi} \left( \chi_{i1s}^{\dagger} \chi_{i1s}^{\blank} - \chi_{i2s}^{\dagger} \chi_{i2s}^{\blank} \right)\,.
        \label{eq:H_U_tight_binding}
    \end{equation}
     As is well known, a non-zero $U$ leads to the opening of a band gap in bulk BLG, $E_{\text{g}} \simeq |U| \gamma_1/\sqrt{\gamma_1^2+U^2}$. The perpendicular electric field allows for the creation of a gapped conduction channel, which facilitates the formation of BLG QDs \cite{Eich2018,Kurzmann2019b,Banszerus2020,Banszerus2021,Kurzmann2021,Kurzmann2019a,Banszerus2022,Gachter2022,Banszerus2023,Garreis2024,Adam2025,Denisov2025,Jing_2025}.  Additionally, the Zeeman term, $H_{Z}$, which couples the electron spin to the external magnetic field is:
    \begin{equation} 
       H_{Z} = \frac{1}{2}\mu_{\text{B}}^{\blank} g_{0}^{\blank}  B_{z}^{\blank} \sum_{i,l,\chi} \chi_{il}^{\dagger} s_z \chi_{il}\,,
    \end{equation}
    where $\mu_B$ is the Bohr magneton and $g_0=2$ is the free electron $g$-factor. This term is responsible for the lifting of spin degeneracy of Kramer's doublets.

    \subsubsection{A Prelude to the Confinement Potential}
    
    Here, we present our choice of confinement potential to keep a summary of all contributions to the tight-binding Hamiltonian in one place. We provide details regarding the various choices of confinement potential in Sec. \ref{subsec:Confinement Potential} and justify why a symmetric mass confinement both accurately captures the behaviour of a gate-defined BLG QD and allows for near-exact matching with continuum models with circular symmetry ($C_{\infty v}$). For the remainder of the paper, we take our confinement potential to be defined by a layer-symmetric staggered potential (i.e. a mass term),
    \begin{equation}
     V_{C} = H_{\Delta}^{\blank} = \frac{1}{2}\sum_{i,s,l} \Delta_{i}^{\blank} \left(b_{ils}^{\dagger}b_{ils} - a_{ils}^{\dagger}a_{ils}^{\blank}\right)\,.
        \label{eq:H_Delta_tight_binding}
    \end{equation}
    such that the mass, $\Delta_{i}$, is given a spatial profile to define the QD edge.  
    
    We finish this section with a remark about our numerical  implementation \footnote{The python package is used to create the BLG flake and set up the $(2 N) \times (2 N)$ sparse Hamiltonian, where $N$ is the total number of carbon atoms and the factor of two accounts for the two possible spin states. The spectrum is obtained by solving the standard eigenvalue problem using the {\ttfamily ARPACK} software built into the {\ttfamily SciPy} python package. The stopping criterion for the eigenvalues uses a tolerance equal to machine precision.}. In order to avoid unphysical finite size effects, we will solve the eigenvalue problem for a regular hexagon BLG flake  with only armchair edges. This effectively suppresses localized edge states that are known to emerge in finite flakes with zigzag edges \cite{castro_2008}. The key parameters in determining the flake size are the QD radius and the QD barrier height as defined by the spatial profile of the confinement potential (Sec. \ref{subsec:Confinement Potential}).
    
    \subsection{Continuum Hamiltonian} \label{Sec_Cont_Ham}

    The electronic states have well defined valley quantum number provided that the typical dimension of the region where the QD is formed is larger than the lattice spacing. We thus expect that a long-wavelength, continuum description yields quantitative predictions consistent with an atomistic tight-binding model for real size structures. However, to our best knowledge, the equivalence of the two approaches has never been demonstrated in previous work (Ref. \cite{daCosta2014} presented an attempt in this direction but finite-size effects prevented a conclusive picture). An important point in this comparison is that the confinement potential in the continuum and atomistic models need to be made as close as possible (see Sec. \ref{subsec:Confinement Potential}). 
     
    We now present the continuum version of the BLG QD Hamiltonian. We use the valley-isotropic basis
    \begin{equation}
    \begin{split}
        \ket{\psi} = &(K,0)^{\text{T}} \otimes (A,B,B',A')^{\text{T}} \otimes (\uparrow,\downarrow)^{\text{T}}
        \\
        &+ (0,K')^{\text{T}} \otimes (B',-A',A,-B)^{\text{T}} \otimes (\uparrow,\downarrow)^{\text{T}},
    \end{split} \label{Basis_def}
    \end{equation}
    with $A$ and $B$ ($A'$ and $B'$) being the sublattices of the top (bottom) layer; see Fig. \ref{Fig:Schematic_Bernal_Stacked_BLG}(b). The bare BLG Hamiltonian (i.e. without proximitization from the TMD) then takes on a block diagonal form with identical blocks in each valley and spin sector, $\mathscr{H}_{0} = \tau_{0} \otimes \mathcal{H}_{0} \otimes s_{0}$ (hereafter, we suppress the explicit writing of the outer product),
    \begin{equation}
        \mathcal{H}_{0} = \begin{pmatrix}
            0 & v\pi_{+}^{\dagger} & \gamma_1 & 0 \\
            v\pi_{+}^{\blank} & 0 & 0 & 0 \\
            \gamma_1 & 0 & 0 & v\pi_{+}^{\blank} \\
            0 & 0 & v\pi_{+}^{\dagger} & 0
        \end{pmatrix},
        \label{Bare_BLG_Hamiltonian}
    \end{equation}
    where $\pi_{+} = k_{x} + i k_{y}$ is the canonical momentum operator in the $K$ valley, $v$ is the Fermi velocity of massless Dirac fermions, and $\gamma_{1}$ is the interlayer tunnelling energy. For the minimum proximitized and electromagnetically-coupled BLG system, we neglect the effects of skew hopping ($\gamma_{3} = \gamma_{4} = 0$) and dimer site energies ($\Delta_{d} = 0$). In real space, the momentum operators take the following form in polar coordinates ($\hbar = 1$)
    \begin{equation}
    \begin{split}
        \pi_{+}^{\blank} &= -i e^{i\theta} \left( \partial_{r} + \frac{i}{r} \partial_{\theta} \right),
        \\
        \pi_{+}^{\dagger} &= -i e^{-i\theta} \left( \partial_{r} - \frac{i}{r} \partial_{\theta} \right),
    \end{split}
    \end{equation}
    with $r$ being the radial position and $\theta$ the azimuthal angle. We may write Eq. (\ref{Bare_BLG_Hamiltonian}) in a more compact manner by introducing the Pauli matrices supplemented with identity for the layer ($\{\mathcal{L}_{i}\}$), pseudospin ($\{\sigma_{i}\}$), valley ($\{\tau_{i}\}$), and spin ($\{s_{i}\}$) degrees of freedom, as $\mathscr{H}_{0} = \tau_{0} \mathcal{H}_{0} s_{0}$ with
    \begin{equation}
    \begin{split}
        \mathcal{H}_{0} = v (\mathcal{L}_{0} \sigma_{x} k_{x} + \mathcal{L}_{z} \sigma_{y} k_{y}) + \frac{\gamma_{1}}{2} \mathcal{L}_{x} (\sigma_{0} + \sigma_{z}).
    \end{split}
    \end{equation}
    We further include a mass term (specified below), so we may introduce a hard edge where the mass tends to infinity to define the QD for a given radius. Our choice of an infinite mass boundary \cite{Schnez_2008,
    Grujic_2011,Giavaras_2011} to approximate the confinement potential  is detailed in Sec. \ref{subsec:Confinement Potential}.
    
    The external magnetic field modifies the momentum operators in  Eq. (\ref{Bare_BLG_Hamiltonian}) according to the standard minimal-coupling scheme. For a homogeneous perpendicular field, we may write the vector potential as $\mathbf{A} = (B_{z}r/2) \mathbf{e}_{\theta}$ by working in the symmetric gauge, thereby giving the minimally coupled momentum operators as (here, $e > 0$ is the elementary charge)
    \begin{equation}
    \begin{split}
        \pi_{+}^{\blank} &= -i e^{i\theta} \left( \partial_{r} + \frac{i}{r} \partial_{\theta} - \frac{e B_{z}}{2} r \right),
        \\
        \pi_{+}^{\dagger} &= -i e^{-i\theta} \left( \partial_{r} - \frac{i}{r} \partial_{\theta} + \frac{e B_{z}}{2} r \right).
        \label{Minimal_coupling}
    \end{split}
    \end{equation}
    Additionally, we consider a Zeeman splitting term, $\mathscr{H}_{Z} = \mu_{B} B_{z} \tau_{0} \mathcal{L}_{0} \sigma_{0} s_{z}$ as well as an interlayer potential, $U$, yielding a contribution of $\mathscr{H}_{U} = (U/2) \tau_{z} \mathcal{L}_{z} \sigma_{0} s_{0}$ to the Hamiltonian.

    By layering a TMD on top of the BLG system with a relative twist of $\theta$, the top layer is endowed with tunable Rashba and intrinsic SOCs, with the intrinsic SOC being split into the spin-valley and native Kane-Mele contributions, $\mathscr{H}_{\text{int}} = \mathscr{H}_{\text{sv}} + \mathscr{H}_{\text{KM}}$. The Rashba, spin-valley, and Kane-Mele SOC manifest in the continuum Hamiltonian as \cite{Li2019,David2019,Peterfalvi2022,Perkins2024b}
    \begin{subequations}
    \begin{gather}
        \begin{split}
            \mathscr{H}_{\text{R}} &= \frac{\lambda_{\text{R}}(\theta)}{2} e^{i\frac{\alpha_{\text{R}}(\theta)}{2} s_{z}} \Big[ (\tau_{0}\mathcal{L}_{0} + \tau_{z}\mathcal{L}_{z}) \sigma_{x} s_{y}
            \\
            &\qquad\qquad- (\tau_{z}\mathcal{L}_{0} + \tau_{0}\mathcal{L}_{z}) \sigma_{y} s_{x} \Big] e^{-i\frac{\alpha_{\text{R}}(\theta)}{2} s_{z}},
        \end{split}
        \\
        \mathscr{H}_{\text{sv}} = \frac{\lambda_{\text{sv}}(\theta)}{2} (\tau_{z}\mathcal{L}_{0} + \tau_{0}\mathcal{L}_{z}) \sigma_{0} s_{z},
        \\
        \mathscr{H}_{\text{KM}} = \frac{\lambda_{\text{KM}}(\theta)}{2} (\tau_{z}\mathcal{L}_{0} + \tau_{0}\mathcal{L}_{z}) \sigma_{z} s_{z},
    \end{gather}
    \end{subequations}
    respectively, with $\lambda_{\text{R}}(\theta)$ and $\lambda_{\text{sv}}(\theta)$ being the twist tunable proximity-induced SOC magnitudes, $\alpha_{\text{R}}(\theta)$ the so-called Rashba phase, and $\lambda_{\text{KM}}(\theta)$ the twisted dependent Kane-Mele SOC magnitude. 
    
    In our continuum treatment, we shall neglect the role of Rashba SOC for two reasons: (i) spin mixing of the resultant ordinary differential equations (ODEs) prevents the admission of an analytic solution; and (ii) our numerically exact tight-binding simulations show that Rashba SOC has a small impact on the energy spectrum, except near level crossings that occur for specific magnetic field values; a detailed analysis is relegated to Ref. \cite{accompanying_paper}. For simplicity, we also neglect the effect of Kane-Mele SOC due to its smalness ($40 \, \mu\text{eV} \lesssim \lambda_{\text{KM}} \lesssim 80 \, \mu\text{eV}$), as noted in Sec. \ref{Tight-binding Hamil_sub_sec}. The total Hamiltonian (analogous to Eq.\ref{eq:1-totalHamiltonian}) we therefore consider here is given by,
    \begin{equation}
        \mathscr{H}(B_{z},U,\lambda_{\text{sv}},\Delta) = \mathscr{H}_{0} + \mathscr{H}_{\text{sv}} + \mathscr{H}_{U} + \mathscr{H}_{Z} + \mathscr{H}_{\Delta}.
        \label{eq:fullHamiltonin_continuum}
    \end{equation}
    
    \subsection{Spinor Component Differential Equations}
    
    We now set out to determine the bound states of a circular proximitized BLG QD of radius $R$. To this end, we solve the eigenvalue problem, $\mathscr{H} \psi(\mathbf{r}) = E \psi(\mathbf{r})$, with an infinite-mass boundary condition (Sec. \ref{subsec:General Infinite Mass Boundary Conditions}). 
    We write the spinor components within a valley $\tau$ for spin $s$ inside the QD as $\psi_{s\tau}(\mathbf{r}) = (\psi_{1s\tau}(\mathbf{r}),\psi_{2s\tau}(\mathbf{r}),\psi_{3s\tau}(\mathbf{r}),\psi_{4s\tau}(\mathbf{r}))^{\text{T}}$. We then employ the ansatz ($\rho = r/R$ and $m \in \mathbb{Z}$)
    \begin{equation}
    \begin{split}
        &\psi_{s\tau}(\mathbf{r}) = e^{im \theta}
        \\
        &\quad\times (\phi_{1s\tau}(\rho), ie^{i\theta} \phi_{2s\tau}(\rho),\phi_{3s\tau}(\rho), ie^{-i\theta} \phi_{4s\tau}(\rho))^{\text{T}},
        \label{Spinor_ansatz_analytic}
    \end{split}
    \end{equation}
    where $m$ is the orbital angular momentum quantum number (see below), to obtain a set of four coupled ODEs in the radial direction within each valley, assuming a symmetric mass term $\mathscr{H}_{\Delta} = (\Delta/2) \tau_{z} \mathcal{L}_{z} \sigma_{z} s_{0}$ (see Sec. \ref{subsec:General Infinite Mass Boundary Conditions} for a detailed discussion),
    \begin{subequations}
    \begin{align}
    \begin{split}
        &\left[\frac{d}{d\rho} + \frac{m+1}{\rho} + \mathcal{B}\rho \right] \phi_{2s\tau}
        \\
        &\quad= \left( \varepsilon_{s} - s \bar{\lambda}_{\text{sv}} \delta_{1,\tau}^{\blank} - \tau \frac{\mathcal{U}}{2} - \tau \bar{\Delta} \right) \phi_{1s\tau} - \bar{t} \phi_{3s\tau},
        \label{Full_ODE_B}
    \end{split}
    \\
    \begin{split}
        &\left[\frac{d}{d\rho} - \frac{m}{\rho} - \mathcal{B}\rho \right] \phi_{1s\tau}
        \\
        &\quad= -\left( \varepsilon_{s} - s\bar{\lambda}_{\text{sv}} \delta_{1,\tau}^{\blank} - \tau \frac{\mathcal{U}}{2} + \tau \bar{\Delta} \right) \phi_{2s\tau},
        \label{Full_ODE_A}
    \end{split}
    \\
    \begin{split}
        &\left[\frac{d}{d\rho} - \frac{m-1}{\rho} - \mathcal{B}\rho \right] \phi_{4s\tau}
        \\
        &\quad= \left( \varepsilon_{s} + s \bar{\lambda}_{\text{sv}} \delta_{-1,\tau}^{\blank} + \tau \frac{\mathcal{U}}{2} + \tau \bar{\Delta} \right) \phi_{3s\tau} - \bar{t} \phi_{1s\tau},
        \label{Full_ODE_Ap}
    \end{split}
    \\
    \begin{split}
        &\left[\frac{d}{d\rho} + \frac{m}{\rho} + \mathcal{B}\rho \right] \phi_{3s\tau}
        \\
        &\quad= -\left( \varepsilon_{s} + s \bar{\lambda}_{\text{sv}} \delta_{-1,\tau}^{\blank} + \tau \frac{\mathcal{U}}{2} - \tau \bar{\Delta} \right) \phi_{4s\tau},
        \label{Full_ODE_Bp}
    \end{split}
    \end{align}
    \label{Full_ODEs}%
    \end{subequations}
    where $\tau = \pm 1$ for the $K/K'$ valley, $s = \pm 1$ for up/down spin, $\delta_{\pm 1,\tau}$ is the Kronecker delta, $\varepsilon_{s} = \varepsilon - s \mathcal{B}_{s}$, and
    \begin{equation}
    \begin{gathered}
        \varepsilon = \frac{R}{v} E, \quad \mathcal{B}_{s} = \frac{R}{v} \mu_{B} B_{z}, \quad \mathcal{B} = \frac{q_{e}B_{z}R^{2}}{2},
        \\
        \bar{t} = \frac{R}{v} \gamma_1, \quad \bar{\lambda}_{\text{sv}} = \frac{R}{v} \lambda_{\text{sv}}, \quad \mathcal{U} = \frac{R}{v} U, \quad \bar{\Delta} = \frac{R}{v} \frac{\Delta}{2},
    \end{gathered}
    \end{equation}
    are the dimensionless parameters of our minimal continuum model. The generic spinor components within each valley map onto specific sublattices within each layer according to the valley isotropic basis defined in Eq. (\ref{Basis_def}),
    \begin{equation}
    \begin{split}
        &(\phi_{1s\tau},\phi_{2s\tau}, \phi_{3s\tau}, \phi_{4s\tau})
        \\
        &\quad\rightarrow \begin{cases}
            (\phi_{As}^{K}, \phi_{Bs}^{K}, \phi_{B's}^{K}, \phi_{A's}^{K}), &\tau = 1 \equiv K \\
            (\phi_{B's}^{K'}, \phi_{A's}^{K'}, \phi_{As}^{K'}, \phi_{Bs}^{K'}), &\tau = -1 \equiv K'
        \end{cases}.
    \end{split}
    \end{equation}
    With the use of an appropriate boundary condition, we can obtain the energy spectrum for a proximitized BLG QD from the general solutions for this set of ODEs.
    
    We note that the trial wavefunctions in Eq. (\ref{Spinor_ansatz_analytic}) are simultaneous eigenstates of $\mathscr{H}$ and the effective orbital angular momentum, $\tilde{l}_{z}$, which in the valley-isotropic basis reads as (see Appendix \ref{Orb_ang_sec})
    \begin{equation}
        \tilde{l}_{z} = -i\partial_{\theta} + \frac{1}{2} \mathcal{L}_{z} (\sigma_{z} - \sigma_{0}),
        \label{Eff_orb_ang_op}
    \end{equation}
    with the the second term representing the internal pseudospin momentum operator of a Bernal-stacked BLG. This operator has integer spectrum, $\tilde{l}_{z} \psi_{s\tau}(\mathbf{r}) = m \psi_{s\tau}(\mathbf{r})$, which allow us to label the eigenstates by valley, orbital and spin quantum numbers.

       \begin{figure}
        \centering
        \includegraphics[width=\linewidth]{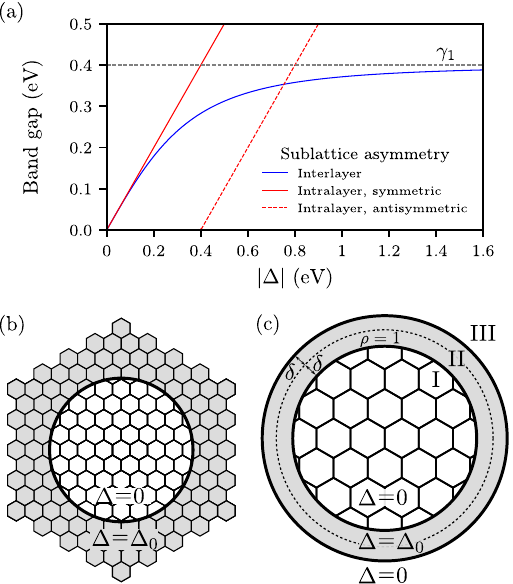}
        \caption{(a): Variation of the band gap between the valence and conduction bands of a BLG flake with homogeneous interlayer potential, symmetric mass, and anti-symmetric mass $\Delta$. $\gamma_0=3.1$ eV and $\gamma_1= 0.4$ eV. (b): System considered in the tight-binding model: an hexagonal (armchair) BLG flake, with a circular gate-defined QD embedded in it. (c): Depiction of the infinite mass boundary condition with the three regions indicated, their associated masses, and widths scaled in terms of the QD radius.}
        \label{system_schematics_and_bandgap_plot}
    \end{figure}
    
    \subsection{General Infinite Mass Boundary Conditions} \label{subsec:General Infinite Mass Boundary Conditions}

    \begin{figure}[t]
        \centering
        \includegraphics[]{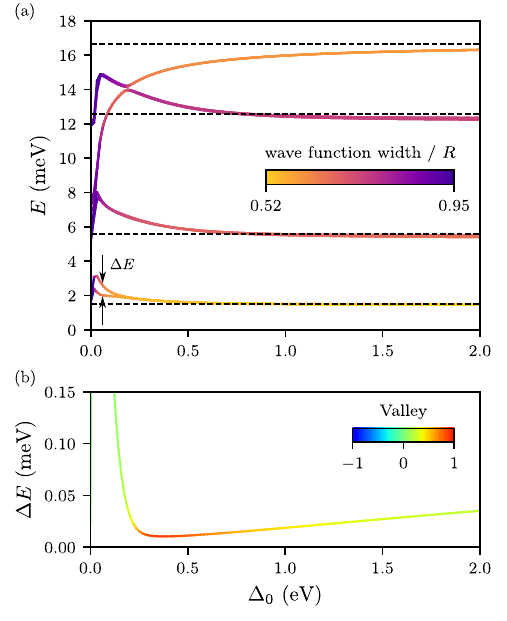}
        \caption{\textbf{(a)}: Evolution of the tight-binding energy levels with the confinement potential height $\Delta_0$ for a circular BLG QD  for an $R = 30$ nm. The colorbar indicates the real space root-mean-square width of the wavefunction, serving as a quantitative measure of the spatial spread of QD bound states. Horizontal dashed lines indicate continuum energy levels, for which $\Delta_0\rightarrow\infty$ (infinite mass boundary condition). A small magnetic field ($B=5$ mT) is applied. \textbf{(b)}: Energy gap between the two lowest energy spin-degenerate pairs of levels as a function of $\Delta_0$, with the color representing the valley number of the lowest-energy level. We used $v = 10^{6} \text{ ms}^{-1}$ ($\gamma_{0} = 3.1$ eV, $a_{\text{cc}} = 0.142$ nm) and $\gamma_1 = 0.4$ eV.}
        \label{fig:Delta0_evolution}
    \end{figure}
    
    For monolayer graphene systems, the creation of a QD is not a simple task due to Klein tunneling preventing electrical confinement of the electrons; the electrons behave as massless Dirac fermions and so have no classically forbidden region around the barrier imposed by an applied electric field \cite{Katsnelson2006,Beenakker2008} (see Ref. \cite{Renjun_2018} for the conditions under which Klein tunneling manifests in BLG). However, this challenge is easily bypassed either by introducing a mass term throughout the graphene QD paired with the usual gate confinement \cite{Recher2009} or by defining a hard edge with an infinite mass in place of a simple potential \cite{Masir2011}, both allowing for the confinement of electrons within some finite region with well-defined energy levels and wavefunctions. In moving to Bernal BLG, the issue of Klein tunneling is no longer prevalent due to the possibility of inducing a gap by applying an electric field and thereby allowing for the confinement of electrons via standard electrical gating methods \cite{Eich2018,Kurzmann2019b,Banszerus2020,Banszerus2021,Kurzmann2021,Kurzmann2019a,Banszerus2022,Gachter2022,Banszerus2023,Garreis2024,Adam2025,Denisov2025,Jing_2025}. Here, we use a regular mass term within each layer (i.e. a layer-symmetric mass term) to create a hard wall barrier at the QD edge. To help gain intuition into the different types of potential barriers that can be used to generate confinement, we show in Fig. \ref{system_schematics_and_bandgap_plot}a the evolution of the bulk band gap in  BLG for 3 different scenarios: an interlayer potential (i.e. out-of-plane electric field), a symmetric mass, and an anti-symmetric mass, all characterized by the scale $\Delta$. Here we see that the interlayer potential dependence of the band gap exhibits asymptotic behavior towards a maximum value representing the interlayer hopping $\gamma_1$, which indicates a maximum barrier height and thus not yielding a hard edge to the QD. 
    
    To realize a hard edge and hence form a QD, we add a layer-symmetric mass term to the BLG Hamiltonian
    \begin{equation}
    \mathscr{H}_{\Delta} = \frac{\Delta}{2} \tau_{z} \mathcal{L}_{z} \sigma_{z} s_{0}.   
    \end{equation} 
    The advantage of a symmetric mass is that it perfectly emulates the behavior of an applied electric field in the low-energy regime. We demonstrate this in Fig. \ref{system_schematics_and_bandgap_plot}(a), where the \textit{bulk band gap} of BLG is seen to evolve linearly with the energy scale of the mass term, i.e. $E_g(\Delta)=\Delta$. Likewise, the band gap induced by an interlayer potential also initially evolves linearly with $\Delta$ before tapering to its asymptotic value for $\Delta \gtrsim 0.2$ eV. In contrast, the anti-symmetric mass band gap remains unchanged and equal to zero until a threshold value, $\Delta = \gamma_1$ (0.4 eV, in our example), after which it evolves linearly with $\Delta$. This similarity between the symmetric mass and interlayer potential can be traced back to the sublattice sites that dominate the low-energy physics \cite{mccann_electronic_2013}. Specifically, the dimer sites, $A$ and $B'$, possess an additional energy shift due to their direct overlap, thus leaving the low-energy states to reside primarily on the non-dimer sites, $B$ and $A'$. When a layer-symmetric mass term is present, these sites acquire opposite signs in their mass terms, $-\Delta$ on site $B$ and $\Delta$ on $A'$, and thus appears equivalent to an interlayer potential. For energies exceeding the interlayer hopping energy, $\gamma_1$, the BLG wavefunctions are distributed over all 4 sublattices and the staggered and interlayer potentials cease to behave similarly.

    \subsection{Confinement Potential}\label{subsec:Confinement Potential}
     
    \subsubsection{Tight-Binding Model}\label{subsubsec:General Infinite Mass Boundary Conditions - Tight-binding model}
    In the tight-binding model, a circular QD with radius $R$ is implemented by setting the mass term $\Delta$ equal to zero within the circular region, and equal to a finite value, $\Delta = \Delta_0$, in the rest of the flake, i.e.
      \begin{equation}
        \Delta(r) = \begin{cases}
            \Delta_{0}, \quad & r > R \\
            0, \quad & r < R
        \end{cases}.
        \label{Mass_function_tb}
    \end{equation}    
    This is shown schematically in Fig. \ref{system_schematics_and_bandgap_plot}(b). In the numerics, we consider a hexagonal BLG flake whose side length is comprised of $100$ elementary graphene hexagons. This corresponds to a BLG flake with side length $L \sim 42.3$ nm and a minimal distance of $d \sim 36.6$ nm from the flake center to the flake edge. As expected, our numerical tests demonstrate that a large $\Delta_0$ strongly suppresses the wavefunction outside the BLG QD, such that the hexagonal flake boundary has little effect on the energy levels, even when the minimal flake boundary distance is only slightly larger than the QD radius (i.e. $d/R \gtrsim 1.1$). This is substantiated by Fig. \ref{fig:Delta0_evolution}(a), which shows that the tight-binding energy levels approach the infinite mass BC continuum levels for large $\Delta_0$. However, by increasing $\Delta_0$ we magnify intervalley scattering at the QD boundary and may eventually hinder comparison with our continuum model -- which neglects intervalley processes -- if $\Delta_{0}$ is taken to be too large. Figure \ref{fig:Delta0_evolution}(b) provides an indication for the effect of intervalley scattering, which is strong in two regimes: (1) for a low confinement potential, the wavefunctions are strongly coupled to the flake edges, and (2) for a high confinement potential, with the sharp edge as the culprit. With the application of a small magnetic field that splits and valley-polarizes the energy levels (more on this in Sec. \ref{Results_sec}), the valley number can also serve as a quantitative measure of intervalley scattering: in the two aforementioned regimes, the wavefunction is delocalized between the valleys (i.e., a valley number of $\sim 0$). As a compromise between agreement with the minimal continuum model and the moderate to low confinement potentials of experimental QD setups, we set $\Delta_0=2$ eV and $R = 30$ nm. We note that Ref. \cite{Banszerus2020} employs a confinement staggered potential with the same barrier height to model experimental transport data for a BLG QD device, which adds confidence to our choice of parameters. Enhanced models of BLG QDs with more realistic geometries and $\Delta$-spatial profiles are investigated in the accompanying paper \cite{accompanying_paper}. 
    
    \begin{figure*}
        \centering
        \includegraphics[]{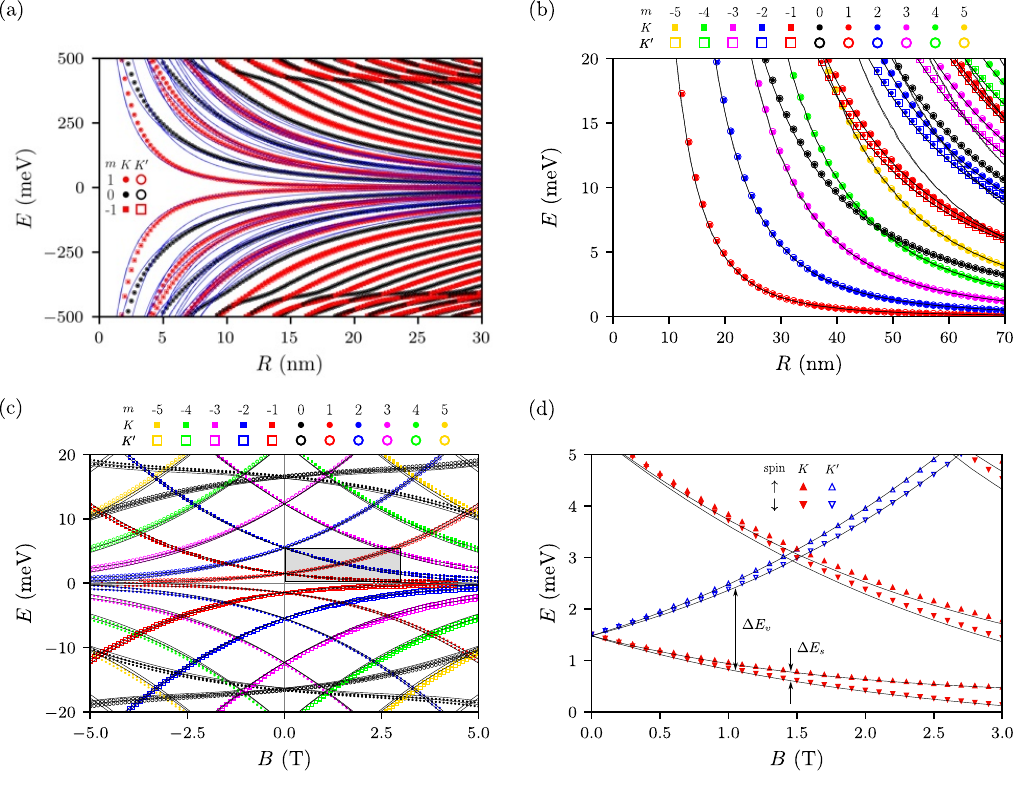}
        \caption{Continuum (markers) and tight-binding (solid lines) model results for the evolution of energy levels with QD radius (a,b) and magnetic field (c,d). In all cases we take $\lambda_{\text{sv}} = U = 0$. The radial evolution in (a, b) is without a magnetic field. \textbf{(a)}: The continuum energy levels are shown for states with $|m| \leq 1$,  while we restrict the tight-binding energies to the $80$ levels closest to $E = 0$. \textbf{(b)}: Comparison of models with a smaller energy window over a larger range of QD radii, retaining all continuum states with $|m| \leq 5$ and applying no restriction to the tight-binding results. \textbf{(c)}: Magnetic field sweep for a QD with $R = 30$ nm. Here we show continuum levels possessing $|m| \leq 5$ compared to unconstrained tight-binding levels. \textbf{(d)}: A zoom in on the shaded region in panel (c), emphasising the difference between the spin-Zeeman energy splitting ($\Delta E_s$) and the valley-Zeeman splitting ($\Delta E_v$), resulting from the topological magnetic moment. The tight-binding model uses a confinement potential with $\Delta_{0} = 2$ eV. Both models use $v \simeq 10^{6} \text{ ms}^{-1}$ ($\gamma_{0} = 3.1$ eV, $a_{0} = \sqrt{3}a_{\text{cc}}$ nm, $a_{\text{cc}} = 0.142$ nm) and $\gamma_1 = 0.4$ eV.}
        \label{RnB_evolution}
    \end{figure*}

    \subsubsection{Continuum Model}
    
    To model a QD analytically, we employ an infinite mass boundary condition akin to Refs. \cite{Masir2011,daCosta2014}, where the mass term is taken to infinity in a thin annulus at the the QD radius and zero elsewhere, see Fig. \ref{system_schematics_and_bandgap_plot}(c),
    \begin{equation}
        \Delta(\rho) = \begin{cases}
            \Delta_{0}, \quad &1 - \delta \leq \rho \leq 1 + \delta \\
            0, \quad &\text{otherwise}
        \end{cases}.
        \label{Mass_function}
    \end{equation}
    Here, $2\delta$ is the thickness of the massive region, $\delta \ll 1$, and $\text{sgn}(\Delta_{0})$ determines the layer biasing of a state due to electrical confinement defining the QD. By introducing three separate regions, the radial spinor components will take on different forms: $\phi_{i}^{\text{(I)}}$, $\phi_{i}^{\text{(II)}}$, and $\phi_{i}^{\text{(III)}}$ in regions I, II, and III, respectively. Our interest is in region I since this corresponds to the QD.

    With the details provided in Appendix \ref{IMBC_derivation_sec}, by imposing that $|\Delta_{0}| \rightarrow \infty$ and $\delta \rightarrow 0$ we obtain the following boundary conditions for the region I radial spinor components within each valley ($\tau_{\Delta_{0}}^{\blank} = 
    \tau \text{ sgn}(\Delta_{0})$ and $\xi = \pm 1$),
    \begin{equation}
        \left[ \phi_{4s\tau}^{\text{(I)}} + i \xi \tau_{\Delta_{0}}^{\blank} \phi_{2s\tau}^{\text{(I)}} - i \xi \phi_{1s\tau}^{\text{(I)}} + \tau_{\Delta_{0}}^{\blank} \phi_{3s\tau}^{\text{(I)}} \right] \Big|_{\rho = 1} = 0,
    \label{IMBCs}%
    \end{equation}
    The symmetric mass bondary condition contains information of an effective electric field providing a layer bias through the appearance of $\text{sgn}(\Delta_{0})$. To enhance the effect of the proximity-induced SOC upon positive energy levels closest to charge neutrality, we shall take $\Delta_{0} < 0$ to increase the layer polarisation of these states in the proximitized layer.

    \section{Results} \label{Results_sec}
    
    \subsection{Solving the Continuum Model}
    
     Having already outlined the procedure of determining the energy levels of a proximitized BLG QD using a purely numerical tight-binding approach, we now change gears to the semi-analytical continuum approach. In Sec. \ref{Sec_Cont_Ham} we established the ODEs describing the eigenfunctions of the BLG QD [Eq. (\ref{Full_ODEs})]. Despite their intricate form, these coupled ODEs can indeed be solved for the general solutions in terms of confluent hypergeometric functions. We reserve the derivation and exact expressions of the radial spinor components for Appendix \ref{Spinor_components_sec} given their cumbersome forms. However, we note that the general solutions to these coupled ODEs  can be written in the form $\phi = \alpha f_{1}(B,U,\lambda_{\text{sv}};\rho) + \beta f_{2}(B,U,\lambda_{\text{sv}};\rho)$, where $f_{1,2}$ are generic functions, while $\alpha$ and $\beta$ are integration constants. Substituting the expressions for the spinor components [Eq. (\ref{Full_spninor_components})] into Eq. (\ref{IMBCs}) yields a matrix problem of the form
    \begin{equation}
        \mathcal{D}_{\tau} \begin{pmatrix}
            \alpha \\
            \beta
        \end{pmatrix}
        = \mathbf{0},
        \qquad
        \mathcal{D}_{\tau} = \begin{pmatrix}
            \mathcal{D}_{\tau,++} & -\mathcal{D}_{\tau,-+} \\
            \mathcal{D}_{\tau,+-} & -\mathcal{D}_{\tau,--}
        \end{pmatrix},
    \end{equation}
    which is satisfied by $\text{Det}(\mathcal{D}) = 0$. The eigenvalues of the proximitized BLG QD system can then be found by solving the self-consistent equation generated by the vanishing determinant. For the case of symmetric confinement with a proximitized layer bias ($\Delta_{0}^{\blank} < 0$), we obtain
    \begin{widetext}
        \begin{equation}
        \begin{split}
            \mathcal{D}_{\tau,\mu\nu} &= 4 \left[ \bar{t} \varepsilon_{s}^{+} (\varepsilon_{s}^{-} - \tau s \bar{\lambda}_{\text{sv}}^{\blank}) - i \nu \tau \left( \varepsilon_{s}^{\blank} + \tau \frac{\mathcal{U}}{2} + s \bar{\lambda}_{\text{sv}}^{\blank} \delta_{-1,\tau} \right) \Upsilon_{s,\tau}^{\mu} \right] A_{s,\tau}^{\mu} \mathcal{B} F(A_{s,\tau}^{\mu} + 1, |m|+2; \mathcal{B})
            \\
            &\quad+ 2(|m|+1) \Bigg[ \bar{t} \varepsilon_{s}^{+} \left\{ |m| + m + \frac{\nu(1-\tau) + 1 + \tau}{2} \left( \varepsilon_{s}^{\blank} + \tau \frac{\mathcal{U}}{2} + s \bar{\lambda}_{\text{sv}}^{\blank} \delta_{-1,\tau}^{\blank} \right) \right\} (\varepsilon_{s}^{-} -\tau s \bar{\lambda}_{\text{sv}}^{\blank})
            \\
            &\qquad\qquad\,+ i \nu \left\{ \varepsilon_{s}^{+} (\varepsilon_{s}^{-} -\tau s \bar{\lambda}_{\text{sv}}^{\blank}) - \tau (|m|-m-2\mathcal{B}) \left( \varepsilon_{s}^{\blank} + \tau \frac{\mathcal{U}}{2} + s \bar{\lambda}_{\text{sv}}^{\blank} \delta_{-1,\tau} \right) \right\} \Upsilon_{s,\tau}^{\mu} \Bigg] F(A_{s,\tau}^{\mu}, |m|+1; \mathcal{B}),
        \end{split}
        \end{equation}
    where we have introduced the following for notational convenience,
    \begin{equation}
    \begin{gathered}
        \Upsilon_{s,\tau}^{\pm} = 2\mathcal{B} + s \bar{\lambda}_{\text{sv}}^{\blank} \varepsilon_{s}^{-} + \tau \left( \mathcal{U} \varepsilon - \frac{\bar{\lambda}_{\text{sv}}^{2}}{2} \pm \Lambda_{s,\tau}^{\blank} \right)\!, \, 
        A_{s,\tau}^{\pm} = \frac{|m|+m+1}{2} + \frac{1}{4\mathcal{B}} \left( \tau ( s \bar{\lambda}_{\text{sv}}^{\blank} \varepsilon_{s}^{-} \pm \Lambda_{s,\tau}^{\blank} ) - \frac{\bar{\lambda}_{\text{sv}}^{2}}{2} - \varepsilon_{s}^{2} - \frac{\mathcal{U}^{2}}{4} \right)\!,
        \\
        \Lambda_{s,\tau}^{\blank} = \sqrt{\left( 2\mathcal{B} + \tau \mathcal{U} \varepsilon_{s}^{\blank} + s \bar{\lambda}_{\text{sv}}^{\blank} \varepsilon_{s}^{-} - \tau \frac{\bar{\lambda}_{\text{sv}}^{2}}{2} \right)^{2} + \varepsilon_{s}^{+} (\varepsilon_{s}^{-} - \tau s \bar{\lambda}_{\text{sv}}^{\blank}) \bar{t}^{2}},
    \end{gathered}
    \end{equation}
    $\varepsilon_{s}^{\pm} = \varepsilon_{s}^{\blank} \pm \mathcal{U}/2$, and $F(a,b;x)$ are confluent hypergeometric functions.
    \end{widetext}

    \subsection{BLG QD: Zero Spin-Orbit Coupling}
    We start by studying the variation of the energy levels with the QD radius for zero magnetic field. Our results are summarized in Fig. \ref{RnB_evolution}. For sake of visual clarity, we note that the continuum results are shown for a limited range of $m$ values as indicated in the panels. Figures \ref{RnB_evolution}(a)-(b) show that increasing the QD radius yields a monotonic decrease in the magnitude of low-lying energy levels  and avoids a changing of their signs as well, i.e. $\text{sgn}(E_{n}(B))$ remains constant. Moreover, we immediately see that the energy levels exhibit the expected time-reversal symmetry (TRS), $E_{K,m} = E_{K',-m}$, and particle-hole symmetry, $E_{K,m} = -E_{K,-m}$, due to the absence of the interlayer skew hopping terms in our minimal model. Naturally, in the absence of TRS breaking and spin-splitting mechanisms, the energy levels are four-fold degenerate. In the low-energy regime, the level of agreement between the continuum and the tight-binding results is excellent as claimed earlier. This is particularly clear in Fig. \ref{RnB_evolution}(b), focused on the energy range $0 \le E\le 20$ meV.

    Next, we fix $R = 30$ nm, comparable to typical BLG QD sizes \cite{Eich2018,Kurzmann2019b,Banszerus2020,Banszerus2021,Kurzmann2021,Kurzmann2019a,Banszerus2022,Gachter2022,Banszerus2023,Garreis2024,Adam2025,Denisov2025,Jing_2025}, and vary the out-of-plane magnetic field. The magnetic field evolution of the spectrum is shown in Fig. \ref{RnB_evolution}(c).  Focusing on the low-lying states [Fig. \ref{RnB_evolution}(d)], we see that, while a magnetic field breaks TRS and lifts spin degeneracy, the Zeeman splitting ($\Delta E_s$) is minimal in comparison to the valley splitting ($\Delta E_v$) due to the enhanced valley $g$-factors characterizing the strength of the topological (valley) magnetic moment. Specifically, for $B_{z} \sim 1$ T the associated Zeeman splitting is $\Delta E_s \sim 0.12$ meV, which is an order of magnitude smaller than the level splitting shown in Fig. \ref{RnB_evolution}(d). This indicates that the  valley $g$-factor ($g_v$) is of the order of 10, in good agreement with previous theoretical studies  (predicting $10\lesssim g_v \lesssim 200$ \cite{Knothe2018,Moulsdale2020}) and experimental observations (where the valley $g$-factors of low-lying states lie typically in the 10--15 range \cite{Overweg2018,Kraft2018}). 
    
    Motivated by the large level splittings displayed by the BLG QD [Fig. \ref{RnB_evolution}(d)], we calculate $g_{v}$ of low-lying states with a view to determine how the valley $g$-factor depends on the angular momentum quantum number. We note that the evolution of energy levels with magnetic field is non-linear at intermediate-large fields and so the notion of a constant $g$-factor strictly applies in the $B\rightarrow 0$ limit. Thus, to calculate $g_{v}$, we determine the energy levels at $B_{1} = 10^{-5}$ T and $B_{2} = 2 \times 10^{-5}$ T, and define the valley $g$-factor for the $i^{\text{th}}$ state as
    \begin{equation}
        g_{v,i} = \frac{1}{m_{i} \mu_{B}} \frac{E_{i}^{(0)}(B_{2})-E_{i}^{(0)}(B_{1})}{B_{2} - B_{1}},
    \end{equation}
    where $m_{i}$ is the orbital quantum number of state $i$, and $E_{i}^{(0)}(B) = E_{i}^{\null}(B) - s \mu_{B}^{\null} B$ is the energy of state $i$ at magnetic field $B$ with the Zeeman contribution removed. We take $B_{1} = 10^{-5}$ T since the spinor components based upon confluent hypergeometric functions that solve the ODEs in Eq. (\ref{Full_ODEs}) with $\Delta = 0$ do not collapse down to their zero-field counterparts in terms of Bessel functions when $B = 0$, see Appendix \ref{Spinor_components_sec}. We find $g_{v}$ to differ between the various states but is generally of order 10 for the 30 nm system with no interlayer potential, see Table \ref{gFactors}. The high angular momentum states are seen to carry particularly large valley magnetic moments, which explains the low-field behavior seen in Fig. \ref{RnB_evolution}(c).
    
    \begin{table}[]
    \caption{Table of states with $|E| \leq 20$ meV and their corresponding valley $g$-factors for a system with $U = \lambda_{\text{sv}} = 0$ in the limit $B \rightarrow 0$. The calculated $g$-factors were all seen to be approximately integers, so we give these integer values here. The states are written in the form $\ket{\tau,m,s}$.}
        \centering
        \begin{tabular}{c c}
             $g_v$ & States ($\ket{\tau,m,s}$) \\
             \hline\hline
             $21.0$ & $\ket{K,3,\uparrow}$, $\ket{K,3,\downarrow}$, $\ket{K',-3,\uparrow}$, $\ket{K',-3,\downarrow}$ \\
             $18.0$ & $\ket{K,2,\uparrow}$, $\ket{K,2,\downarrow}$, $\ket{K',-2,\uparrow}$, $\ket{K',-2,\downarrow}$ \\
             $12.9$ & $\ket{K,1,\uparrow}$, $\ket{K,1,\downarrow}$, $\ket{K',-1,\uparrow}$, $\ket{K',-1,\downarrow}$ \\
             $-12.9$ & $\ket{K,-1,\uparrow}$, $\ket{K,-1,\downarrow}$, $\ket{K',1,\uparrow}$, $\ket{K',1,\downarrow}$ \\
             $-18.0$ & $\ket{K,-2,\uparrow}$, $\ket{K,-2,\downarrow}$, $\ket{K',2,\uparrow}$, $\ket{K',2,\downarrow}$ \\
             $-21.0$ & $\ket{K,-3,\uparrow}$, $\ket{K,-3,\downarrow}$, $\ket{K',3,\uparrow}$, $\ket{K',3,\downarrow}$ \\
             \hline
        \end{tabular}
        \label{gFactors}
    \end{table}
    
    \begin{figure*}
        \centering
        \includegraphics[]{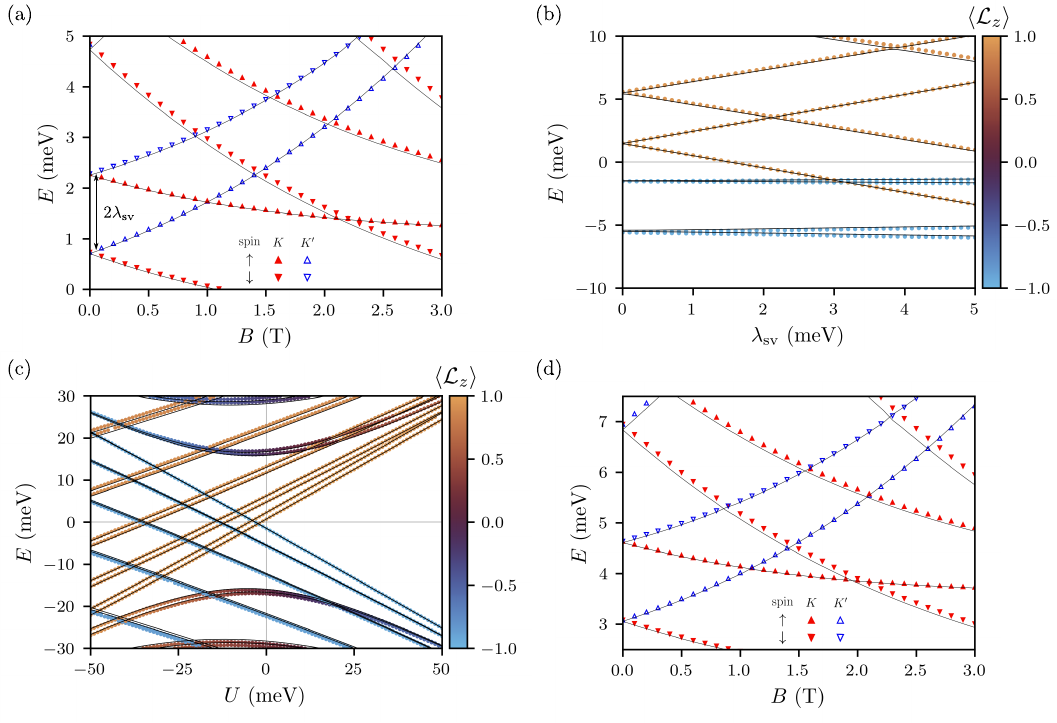}
        \caption{Continuum (markers) and tight-binding (solid lines) model results for the evolution of energy levels with magnetic field (a, d), spin-valley SOC (b) and interlayer potential $U$ (c) for an $R = 30$ nm QD. In (a,c,d) we take $\lambda_{\text{sv}} = 0.8$ meV. \textbf{(a)}: Magnetic field evolution with spin-valley coupling splitting the Kramer's pairs by $2 \lambda_{\text{sv}}$. No interlayer potential $U$ is present. \textbf{(b)}: The spin-valley evolution for $B=0$, with the colormap illustrating the layer polarization of the eigenstates. Note that SOC has little effect on states localized in the layer without proximitization. \textbf{(c)}: Energy levels as a function of the interlayer potential $U$, with the layer polarization indicated by the colormap. \textbf{(d):} Magnetic field evolution similar to (a), but with $U = 5$ meV and the energy window shifted by $2.5$ meV. The tight-binding model uses a confinement potential of $\Delta_{0} = 2$ eV. Both models use $v \simeq 10^{6} \text{ ms}^{-1}$ ($\gamma_{0} = 3.1$ eV, $a_{0} = \sqrt{3}a_{\text{cc}}$ nm, $a_{\text{cc}} = 0.142$ nm) and $\gamma_1 = 0.4$ eV.}
        \label{BnsvnU_evolution}
    \end{figure*}
    
    \subsection{Proximitized BLG QD: Spin-Valley Coupling}
    
    The spin-valley SOC breaks the spin degeneracy within a valley while leaving global TRS intact \cite{perkins_spintronics_2023}; only with the application of a magnetic field will the four-fold degeneracy be lifted. Figure \ref{BnsvnU_evolution}(a) shows the magnetic field evolution of the energy levels  with $\lambda_{\text{sv}}=0.8$ meV. The most significant consequence of this spin-conserving SOC is to produce a giant spin-valley-locked splitting of the QD levels [which far exceeds the Zeeman splitting; c.f. Fig. \ref{RnB_evolution}(d)]. This is well illustrated by the first four positive energy levels, namely $|K,-1,\downarrow\rangle,|K^\prime,1,\uparrow\rangle,|K,-1,\uparrow\rangle$ and $|K^\prime,1,\downarrow\rangle$ (in ascending energy order). While in the absence of proximitization, the spin-valley splitting of Kramer's pairs due to intrinsic SOC would be difficult to discern on the  scale  of Fig. \ref{BnsvnU_evolution}(a), here we see a  splitting of $1.6 \text{ meV} =  2 \lambda_{\text{sv}}$. In contrast, $\lambda_{\text{sv}}$ has a reduced effect on the negative energy levels. We illustrate this difference in Fig. \ref{BnsvnU_evolution}(b), where we see that while all zero-field energy levels evolve linearly with $\lambda_{\text{sv}}$, the slope (and thus the Kramer's pairs splitting) is almost negligible for the negative energy levels on the plot scale, unless $\lambda_{\text{sv}}$ exceeds 2 meV. Note that in this figure $B=0$, and hence all the states remain two-fold degenerate. 
    
    The different sensitivity of positive and negative energy eigenstates to proximity effects is a natural consequence of the symmetric infinite mass boundary condition, which results in a strong layer polarization of the eigenstates. As demonstrated by the color scale in Fig. \ref{BnsvnU_evolution}b (indicating the degree of layer polarization), the positive energy states are localized heavily in the proximitized layer containing the proximity-induced SOC. On the contrary, negative energy states are localized in the layer furthest from the TMD layer, at least for not too large $\lambda_{\text{sv}}$. This behavior is a consequence of low-energy states residing primarily on the non-dimer sites, thus giving the states a strong layer bias (see Sec. \ref{subsec:General Infinite Mass Boundary Conditions} for further details).

    These results also allow us to establish unambiguously the importance of spin-orbit twisting effects in the electronic structure of proximitized BLG QDs. While the introduction of a small twist angle, $\theta$, between the BLG and TMD layers arguably leads to very mild changes to the low-lying spectrum, the situation is qualitatively different for large $\theta$. We recall that quasiparticle interference imaging spectroscopy studies \cite{Sun2023} (see also Refs. \cite{Li2019,David2019,Perkins2024b} for a theoretical studies with further insights) found that the spin-valley coupling magnitude   more than doubles between $\theta=0$ and $\theta \approx  20^\circ$ before quickly decreasing to zero at $\theta = 30^\circ$. Thus, put into context with experiments, the exact diagonalization results in Fig. \ref{BnsvnU_evolution}(b) imply that the low-lying states of realistic BLG QDs are sensitive to twisting effects, thus providing new opportunities for quantum state engineering. In particular for $\lambda_{\text{{sv}}}\approx 3$ meV (corresponding to $\theta \approx 20^\circ$ in Ref. \cite{Sun2023}), we see that the 2-fold degenerate Kramer's states $\{|K,-1,\downarrow\rangle,|K^\prime,1,\uparrow\rangle\}$ (which have $E>0$ at $\lambda_{\text{sv}}=0$) cross the first negative energy Kramer's states, i.e. $\{|K,-1,\uparrow\rangle,|K^{\prime},1,\downarrow\rangle\}$. Clearly, similar crossings occur throughout the entire QD spectrum, for example between the second and third positive energy levels for $\lambda_{\text{sv}}\approx 2$ meV. In an accompanying paper, we show that these levels crossings become avoided crossings when the spin-flip Rashba SOC is accounted for. This extra tunability of the QD levels provided by introducing a relative angle rotation between the TMD and BLG layers is interesting as it allows to electrically manipulate spin qubits based on ``clock transitions'' which are robust against magnetic noise \cite{accompanying_paper}.
        
    \subsection{Role of Interlayer Potential}

    The inclusion of an interlayer potential inside the QD primarily acts to alter the gap between energy levels, thereby encouraging new degeneracies and level crossings between states, see Fig. \ref{BnsvnU_evolution}(c). Specifically, we see that applying an interlayer potential to reduce the charge carrier density on the proximitized layer ($U > 0$) monotonically increases the gap between the lowest energy states related by particle-hole reflection, while an increase in the proximitized electron density ($U < 0$) initially reduces this gap to zero before then reopening the gap in a monotonic fashion as $U$ is continually decreased. The evolution of energy levels with $U$ is monotonic and linear for the lowest energy states, whereas some higher energy states exhibit a reversal in gradient when comparing their large $|U|$ behavior, and so do not exhibit gap closing. We attribute this difference in energy level evolution to the layer localization of the states. We can see from Fig. \ref{BnsvnU_evolution}(c) that the states evolving linearly with $U$ have the strongest layer polarizations ($\langle \mathcal{L}_{1} \rangle \gtrsim 0.9$ or $\langle \mathcal{L}_{2} \rangle \gtrsim 0.9$; $\mathcal{L}_{i}$ is the layer $i \in \{1,2\}$ projection operator). This high degree of localization is a consequence of the infinite mass boundary condition looking like an extremely large out-of-plane electric field to these states. As such, the application of finite interlayer potentials have a negligible effect upon their layer localization. In contrast, higher energy states begin to exhibit delocalization across the two layers ($0.4 \lesssim \langle \mathcal{L}_{1,2} \rangle \lesssim 0.6$), and so are more easily influenced by the application of an electric field. That is to say, since these states are not situated solely on the dimer pair or non-dimer pair of sites, they do not view the infinite symmetric mass boundary condition as a giant electric field, and thus may have their layer polarizations changed more easily by an interlayer potential applied across the structure. Flipping the sign of $\Delta_0$ flips the behavior of the spectrum around $U = 0$. In order to retain a gapped spectrum, the confinement mass and the electric field should have the same sign.

    \section{Final Remarks} \label{Conclusions_sec}

    BLG's local gap control, combined with carrier density tunability, long spin relaxation times, and pseudospin degrees of freedom, makes it an attractive system for fundamental studies of electronic correlations and quantum transport \cite{Kurzmann2019b,Knothe2020,Garreis2021}, and a strong contender for innovative spin-based technologies \cite{Gmitra2017}. In this work, we showed theoretically that proximitization of BLG with a high-SOC semiconductor and subject to external out-of-plane electromagnetic fields grants us access to a wide range of tunable control parameters to engineer the single-particle spectrum of truly atomically thin QD systems. Most notably, we demonstrated that level spacings can be changed on demand through experimentally achievable external fields and proximity-induced SOC, lifting the native spin and valley degeneracies of a BLG QD and allowing for the emergence of crossings between states with different valley, orbital and spin quantum numbers. Moreover, we have shown that twisting (i.e. rotational misalignment) of the proximitizing TMD substrate relative to the BLG QD can be used to further control the single-particle spectrum by changing the magnitude of SOC arising from sublattice imbalance, breaking the native (zero field) 4-fold degeneracy of the BLG QD into Kramer's pairs  in a controlled way. Through the combination of proximity-induced SOC and the application of external electromagnetic fields, we gain the ability to tailor the quantum numbers defining the ground state of a single-electron or single-hole QDs formed in BLG. 
    
    Additionally, not only have we illustrated our ability to gain experimental control over the rich spin-valley physics of BLG QDs through proximity-induced SOC, we have provided the first case of excellent matching between atomistic, numerically exact tight-binding methods and analytic continuum methods based upon a minimal model. We further recovered the giant valley $g$-factors generated by the topological moment of BLG of previous studies \cite{Knothe2018,Overweg2018,Kraft2018,Moulsdale2020,Moller2023,Dulisch2025}, thereby supporting the accuracy of the results yielded by our tight-binding and continuum models. Several routes for future studies exploring the novelty of BLG QDs come to mind, e.g. twisting between graphene layers, proximitization of both the top and bottom layers, out-of-plane pressure, and spin-computing applications, with the former three having been simultaneously explored in macroscopic system sizes \cite{Perkins2026arxiv}. We explore some of these routes in a partner paper and show that spin qubits in BLG QDs can be manipulated via pure electrical means using conventional electric dipole spin resonance and a novel approach based on out-of-plane voltage pulses. This work serves as a demonstration of how analytic methods can be used to accurately capture the minimal model behaviour of circular BLG QDs, and provides the real-space toolkit necessary for going beyond the reach of analytic methods by implementing exact tight-binding methods to consider the effect of realistic QD geometries, edge effects, low-symmetry SOC, and more.

    \acknowledgements
    
     DTSP and AF acknowledge support from the Royal Society (London) under Grants No. URF\textbackslash R\textbackslash 191021 and No. RF\textbackslash ERE\textbackslash 210281. DTSP further acknowledges support from EPSRC through Grant Nos. EP/X012557/1 and EP/T034351/1. IV and LC acknowledge support from Research Foundation-Flanders (FWO) and from the University of Antwerp Research Fund (BOF). BJ acknowledges the support of the FWO (FWO/11E5821N). The computational resources and services used in this work were provided by University of York High Performance Computing service (Viking) and the VSC (Flemish Supercomputer Center) funded by the FWO. We thank Daniela F. C. Gonçalves for useful comments on an early version of the manuscript.
        
    \appendix
    
    \section{Orbital Angular Momentum in BLG} \label{Orb_ang_sec}
    
    The conventional orbital angular momentum operator, $l_{z}$, is given by $l_{z} = -i\partial_{\theta}$. However, as is well known for both monolayer and multilayer graphene, $[l_{z},H] \neq 0$ due to the existence of internal pseudospin degrees of freedom. To construct the appropriate operator, let us consider the intralayer components of the Hamiltonian (identical for each valley and spin), $\widetilde{\mathcal{H}}_{0,\mathcal{L}} = v(\sigma_{x}k_{x} + \mathcal{L} \sigma_{y} k_{y})$ with $\mathcal{L} = \pm 1$, and rewrite them as
    \begin{equation}
        \widetilde{\mathcal{H}}_{0,\mathcal{L}} = -iv \left( \sigma_{r}^{\mathcal{L}} \partial_{r} + \mathcal{L} \frac{\sigma_{\theta}^{\mathcal{L}}}{r} \partial_{\theta} \right),
    \end{equation}
    where
    \begin{equation}
        \sigma_{r}^{\mathcal{L}} = \begin{pmatrix}
            0 & e^{-i\mathcal{L}\theta} \\
            e^{i\mathcal{L}\theta} & 0
        \end{pmatrix}, \quad
        \sigma_{\theta}^{\mathcal{L}} = \begin{pmatrix}
            0 & -i e^{-i\mathcal{L}\theta} \\
            i e^{i\mathcal{L}\theta} & 0
        \end{pmatrix},
    \end{equation}
    which possess the following commutation relations
    \begin{equation}
        [\sigma_{z}^{\blank},\sigma_{r}^{\mathcal{L}}] = 2i \sigma_{\theta}^{\mathcal{L}},
        \quad
        [\sigma_{z}^{\blank},\sigma_{\theta}^{\mathcal{L}}] = -2i \sigma_{r}^{\mathcal{L}}.
        \label{Radial_angular_matrix_commutators}
    \end{equation}
    We next consider the commutator of $l_{z}$ and $\widetilde{\mathcal{H}}_{0,\mathcal{L}}$,
    \begin{equation}
        [l_{z},\widetilde{\mathcal{H}}_{0,\mathcal{L}}] = -v \left( \mathcal{L} \sigma_{\theta}^{\mathcal{L}} \partial_{r} - \frac{\sigma_{r}^{\mathcal{L}}}{r} \partial_{\theta} \right),
    \end{equation}
    which can be related back to the original intralayer Hamiltonian by making use of the commutators in \ref{Radial_angular_matrix_commutators},
    \begin{equation}
    \begin{gathered}
        [l_{z},\widetilde{\mathcal{H}}_{0,\mathcal{L}}] = - \left[\frac{\mathcal{L}}{2} \sigma_{z}, \widetilde{\mathcal{H}}_{0,\mathcal{L}} \right]
        \\
        \Rightarrow \left[ l_{z} + \frac{\mathcal{L}}{2} \sigma_{z}, \widetilde{\mathcal{H}}_{0,\mathcal{L}} \right] = 0.
    \end{gathered}
    \end{equation}
    
    Moving onto the full BLG Hamiltonian, we may use the above commutation relation to write
    \begin{equation}
        \left[ l_{z} + \frac{1}{2} \mathcal{L}_{z} \sigma_{z}, \mathcal{H}_{0} \right] = \frac{\gamma_1}{4} [\mathcal{L}_{z} \sigma_{z}, \mathcal{L}_{x}(\sigma_{0} + \sigma_{z})].
    \end{equation}
    We make progress by appreciating that Pauli matrices act only on their relevant DOF, and so we may note that
    \begin{equation}
        [\mathcal{L}_{z} \sigma_{z}, \mathcal{L}_{x}(\sigma_{0} + \sigma_{z})] =  [\mathcal{L}_{z} \sigma_{0}, \mathcal{L}_{x}(\sigma_{0} + \sigma_{z})].
    \end{equation}
    The new commutator is exactly the term we are looking for since $\mathcal{L}_{z} \sigma_{0}$ also commutes with the intralayer component of the Hamiltonian, and hence
    \begin{equation}
        \left[ l_{z} + \frac{1}{2} \mathcal{L}_{z} \sigma_{z}, \mathcal{H}_{0} \right] = \left[ \frac{1}{2} \mathcal{L}_{z} \sigma_{0}, \mathcal{H}_{0} \right].
    \end{equation}
    From this we immediately identify the effective orbital angular momentum operator presented in Eq.\ref{Eff_orb_ang_op}.
    
    \section{Derivation of the Infinite Mass Boundary Conditions} \label{IMBC_derivation_sec}
    
    We consider a mass contribution to the Hamiltonian defined by $\mathscr{H}_{\Delta} = \Delta \tau_{z} \mathcal{L}_{z} \sigma_{z}s_{0}$, with the mass varying according to Eq. (\ref{Mass_function}), corresponding to an annulus of mass centred on the origin (see Fig. \ref{system_schematics_and_bandgap_plot}c). This yields three regions where the radial spinor functions may take different forms: $\phi_{is\tau}^{\text{(I)}}(\rho)$, $\phi_{is\tau}^{\text{(II)}}(\rho)$, and $\phi_{is\tau}^{\text{(III)}}(\rho)$. Continuity of the wavefunction requires
    \begin{equation}
    \begin{split}
        \phi_{is\tau}^{(\text{I})}(1-\delta) &= \phi_{is\tau}^{(\text{II})}(1-\delta),
        \\
        \phi_{is\tau}^{(\text{II})}(1+\delta) &= \phi_{is\tau}^{(\text{III})}(1+\delta).
    \end{split}
    \end{equation}
    It is these conditions that shall allow us to relate the various spinor components.
    
    In the limit of a large mass term, $\bar{\Delta}_{0}$ is much larger than all other energy scales, we may approximate the ODEs in Eq. (\ref{Full_ODEs}) for region II as ($\tilde{\tau} = \tau \, \text{sgn}(\Delta_{0})$)
    \begin{subequations}
    \begin{align}
        \frac{d\phi_{2s\tau}^{\text{(II)}}}{d\rho} &= -\tilde{\tau} |\bar{\Delta}_{0}| \phi_{1s\tau}^{\text{(II)}} - \bar{t} \phi_{3s\tau}^{\text{(II)}},
        \\
        \frac{d\phi_{1s\tau}^{\text{(II)}}}{d\rho} &= -\tilde{\tau} |\bar{\Delta}_{0}| \phi_{2s\tau}^{\text{(II)}},
        \\
        \frac{d\phi_{4s\tau}^{\text{(II)}}}{d\rho} &= \tilde{\tau} |\bar{\Delta}_{0}| \phi_{3s\tau}^{\text{(II)}} - \bar{t} \phi_{1s\tau}^{\text{(II)}},
        \\
        \frac{d\phi_{3s\tau}^{\text{(II)}}}{d\rho} &= \tilde{\tau} |\bar{\Delta}_{0}| \phi_{4s\tau}^{\text{(II)}}.
    \end{align}
    \end{subequations}
    We write this more compactly as a matrix problem
    \begin{subequations}
    \begin{gather}
        \frac{d}{d\rho} \boldsymbol{\Phi}_{s\tau}^{\text{(II)}} = \mathcal{W}_{\tau} \boldsymbol{\Phi}_{s\tau}^{\text{(II)}},
        \\
        \mathcal{W}_{\tau} = \begin{pmatrix}
            0 & -\tilde{\tau} |\Delta_{0}| & 0 & -\bar{t} \\
            -\tilde{\tau} |\Delta_{0}| & 0 & 0 & 0 \\
            0 & -\bar{t} & 0 & \tilde{\tau} |\Delta_{0}| \\
            0 & 0 & \tilde{\tau} |\Delta_{0}| & 0
        \end{pmatrix}.
    \end{gather}
    \label{IMBC_matrix_ODE}%
    \end{subequations}
    By letting $\boldsymbol{\Phi}_{s\tau}^{\text{(II)}} = e^{\lambda \rho} \mathbf{a}$ we reduce this set of ODEs to an eigenvalue problem, $\mathcal{W}_{\tau} \mathbf{a} = \lambda \mathbf{a}$. Specifically, we find the corresponding eigenvalues and eigenvectors of $\mathcal{W}_{\tau}$ to be
    \begin{equation}
        \lambda_{\mu\nu} = \mu \alpha_{\nu}, \quad \mathbf{a}_{\mu\nu} = \left( -\frac{\lambda_{\mu\nu}}{\tilde{\tau}|\bar{\Delta}_{0}|}, 1, i \nu \frac{\lambda_{\mu\nu}}{|\bar{\Delta}_{0}|}, i \nu \tilde{\tau} \right)^{\text{T}},
    \end{equation}
    with $\alpha_{\pm} = [|\bar{\Delta}_{0}|(|\bar{\Delta}_{0}| \pm \bar{t})]^{1/2}$, and $\mu,\nu = \pm 1$. The general solution to Eq. (\ref{IMBC_matrix_ODE}) may then be written as
    \begin{equation}
    \begin{split}
        \boldsymbol{\Phi}_{s\tau}^{\text{(II)}} &= c_{4}^{\blank} \mathbf{a}_{++}^{\blank} e^{\alpha_{+}(\rho-1)} + c_{2}^{\blank} \mathbf{a}_{-+}^{\blank} e^{-\alpha_{+}(\rho-1)}
        \\
        &\quad+ c_{3}^{\blank} \mathbf{a}_{+-}^{\blank} e^{\alpha_{-}(\rho-1)} + c_{1}^{\blank} \mathbf{a}_{--}^{\blank} e^{-\alpha_{-}(\rho-1)}.
    \end{split}
    \end{equation}
    We may then rewrite the wavefunction continuity as
    \begin{equation}
    \begin{split}
        \boldsymbol{\Phi}_{s\tau}^{\text{(I)}}(1-\delta) &= \boldsymbol{\Phi}_{s\tau}^{\text{(II)}}(1-\delta),
        \\
        \boldsymbol{\Phi}_{s\tau}^{\text{(II)}}(1+\delta) &= \boldsymbol{\Phi}_{s\tau}^{\text{(III)}}(1+\delta).
    \end{split}
    \end{equation}
    
    After some tedious algebra, the wavefunction's continuity at the boundaries allows us to construct the following combinations of the radial spinor components,
    \begin{widetext}
        \begin{subequations}
        \begin{align}
            \phi_{4s\tau}^{\text{(III)}}(1) - \phi_{4s\tau}^{\text{(I)}}(1) &= -i\frac{2\alpha_{-}}{|\bar{\Delta}_{0}|}(c_{3} + c_{1}) (e^{\alpha_{-}\delta} - e^{-\alpha_{-}\delta}) - i \tilde{\tau} \left[ \phi_{2s\tau}^{\text{(III)}}(1) - \phi_{2s\tau}^{\text{(I)}}(1) \right],
            \label{IMBC_I_III_combination1}
            \\
            \phi_{1s\tau}^{\text{(III)}}(1) + \phi_{1s\tau}^{\text{(I)}}(1) &= 2(c_{3} + c_{1}) (e^{\alpha_{-}\delta} + e^{-\alpha_{-}\delta}) - i \tilde{\tau} \left[ \phi_{3s\tau}^{\text{(III)}}(1) + \phi_{3s\tau}^{\text{(I)}}(1) \right],
            \label{IMBC_I_III_combination2}
            \\
            \phi_{1s\tau}^{\text{(III)}}(1) - \phi_{1s\tau}^{\text{(I)}}(1) &= 2(c_{4} - c_{2}) (e^{\alpha_{+}\delta} - e^{-\alpha_{+}\delta}) + i \tilde{\tau} \left[ \phi_{3s\tau}^{\text{(III)}}(1) - \phi_{3s\tau}^{\text{(I)}}(1) \right],
            \label{IMBC_I_III_combination3}
            \\
            \phi_{2s\tau}^{\text{(III)}}(1) + \phi_{2s\tau}^{\text{(I)}}(1) &= -\tilde{\tau}\frac{2\alpha_{+}}{|\bar{\Delta}_{0}|}(c_{4} - c_{2}) (e^{\alpha_{+}\delta} + e^{-\alpha_{+}\delta}) - i \tilde{\tau} \left[ \phi_{4s\tau}^{\text{(III)}}(1) + \phi_{4s\tau}^{\text{(I)}}(1) \right],
            \label{IMBC_I_III_combination4}
        \end{align}
        \end{subequations}
        where we have neglected the appearance of $\delta$ in the spinor component arguments since $\delta \ll 1$. Combining Eqs. (\ref{IMBC_I_III_combination1}) and (\ref{IMBC_I_III_combination2}) yields (suppressing the argument of 1  for notational convenience)
        \begin{equation}
            \phi_{4s\tau}^{\text{(III)}} - \phi_{4s\tau}^{\text{(I)}} = -i \tilde{\tau} \left[ \phi_{2s\tau}^{\text{(III)}} - \phi_{2s\tau}^{\text{(I)}} \right] - i \frac{\alpha_{-}}{|\bar{\Delta}_{0}|} \tanh(\alpha_{-}\delta) \left[ \phi_{1s\tau}^{\text{(III)}} + \phi_{1s\tau}^{\text{(I)}} + i \tilde{\tau} \left\{ \phi_{3s\tau}^{\text{(III)}} + \phi_{3s\tau}^{\text{(I)}} \right\} \right].
            \label{IMBC_I_III_combination12}
        \end{equation}
        Likewise, combining Eqs. (\ref{IMBC_I_III_combination3}) and (\ref{IMBC_I_III_combination4}) gives
        \begin{equation}
            \phi_{3s\tau}^{\text{(III)}} - \phi_{3s\tau}^{\text{(I)}} = -i \tilde{\tau} \left[ \phi_{1s\tau}^{\text{(III)}} - \phi_{1s\tau}^{\text{(I)}} \right] - i \frac{|\bar{\Delta}_{0}|}{\alpha_{+}} \tanh(\alpha_{+}\delta) \left[ \phi_{2s\tau}^{\text{(III)}} + \phi_{2s\tau}^{\text{(I)}} + i \tilde{\tau} \left\{ \phi_{4s\tau}^{\text{(III)}} + \phi_{4s\tau}^{\text{(I)}} \right\} \right].
            \label{IMBC_I_III_combination34}
        \end{equation}
    \end{widetext}
    Given that $\bar{\Delta}_{0} \gg \bar{t}$, we may approximate $\alpha_{\pm} \simeq |\bar{\Delta}_{0}|$. Taking $|\bar{\Delta}_{0}| \rightarrow \infty$ and then letting $\delta \rightarrow 0^{+}$ (i.e. a positive infinitesimal), the $\tanh(\alpha_{\pm}\delta) \rightarrow 1$ and the massive annulus becomes an infinitesimally thin wall. Moreover, in taking the annulus to be an infinitely high barrier we prevent the tunnelling of electrons from region I to region III and hence all spinor components in region III must vanish, $\phi_{is\tau}^{\text{(III)}}(1) = 0$. With these considerations in mind, Eqs. (\ref{IMBC_I_III_combination12}) and (\ref{IMBC_I_III_combination34}), respectively, become
    \begin{subequations}
    \begin{align}
        -\phi_{4s\tau}^{\text{(I)}}(1) &= i \tilde{\tau} \phi_{2s\tau}^{\text{(I)}}(1) - i \phi_{1s\tau}^{\text{(I)}}(1) + \tilde{\tau} \phi_{3s\tau}^{\text{(I)}}(1),
        \\
        -\phi_{3s\tau}^{\text{(I)}}(1) &= i \tilde{\tau} \phi_{1s\tau}^{\text{(I)}}(1) - i \phi_{2s\tau}^{\text{(I)}}(1) + \tilde{\tau} \phi_{4s\tau}^{\text{(I)}}(1).
    \end{align}
    \end{subequations}
    Rearranging these equations reproduces the boundary conditions presented in Eq. (\ref{IMBCs}).

    \section{Spinor Components} \label{Spinor_components_sec}
    
    Here we derive and provide the general expressions for the spinor components satisfying the set of coupled ODEs in Eq. (\ref{Full_ODEs}). We shall first consider the case without an proximity-induced SOC or applied out-of-plane electromagnetic fields (i.e. the bare BLG QD) before moving onto the case with all ingredients included. We do this for completeness as the bare BLG QD spinors can be written compactly in terms of Bessel functions \cite{daCosta2014}, as opposed to the confluent hypergeometric functions used for the inclusion of SOC and electromagnetic fields.
    
    \subsection{Bare Bilayer Graphene Quantum Dot}
    
    Setting $B_{z} = 0$, $\lambda_{\text{sv}} = 0 = U$, and focusing on Region I, Eq. (\ref{Full_ODEs}) simplifies drastically to
    \begin{subequations}
    \begin{align}
        \left[\frac{d}{d\rho} + \frac{m+1}{\rho} \right] \phi_{2\tau} &= \varepsilon \phi_{1\tau} - \bar{t} \phi_{3\tau},
        \label{Bare_ODE_B}
        \\
        \left[\frac{d}{d\rho} - \frac{m}{\rho}\right] \phi_{1\tau} &= -\varepsilon \phi_{2\tau},
        \label{Bare_ODE_A}
        \\
        \left[\frac{d}{d\rho} - \frac{m-1}{\rho}\right] \phi_{4\tau} &= \varepsilon \phi_{3\tau} - \bar{t} \phi_{1\tau},
        \label{Bare_ODE_Ap}
        \\
        \left[\frac{d}{d\rho} + \frac{m}{\rho}\right] \phi_{3\tau} &= -\varepsilon \phi_{4\tau},
        \label{Bare_ODE_Bp}
    \end{align}
    \label{Bare_BLG_QD_ODEs}%
    \end{subequations}
    having suppressed the spin index due to its irrelevance to this scenario. We acquire two coupled second-order ODEs by combining Eq. (\ref{Bare_ODE_B}) with Eq. (\ref{Bare_ODE_A}) and Eq. (\ref{Bare_ODE_Ap}) with Eq. (\ref{Bare_ODE_Bp}),
    \begin{subequations}
    \begin{align}
        \phi_{1\tau}'' + \frac{1}{\rho} \phi_{1\tau}' + \left( \varepsilon^{2} - \frac{m^{2}}{\rho^{2}} \right) \phi_{1\tau}^{\blank} &= \varepsilon \bar{t} \phi_{3\tau}^{\blank},
        \\
        \phi_{3\tau}'' + \frac{1}{\rho} \phi_{3\tau}' + \left( \varepsilon^{2} - \frac{m^{2}}{\rho^{2}} \right) \phi_{3\tau}^{\blank} &= \varepsilon \bar{t} \phi_{1\tau}^{\blank},
    \end{align}
    \end{subequations}
    which are mapped onto one another by exchange of $\phi_{1\tau} \leftrightarrow \phi_{3\tau}$. By taking the linear combinations $f_{\pm}(\rho) = \phi_{1\tau}(\rho) \pm \text{sgn}(\varepsilon) \phi_{3\tau}(\rho)$ we arrive at the Bessel differential equation,
    \begin{equation}
        f_{\pm}'' + \frac{1}{\rho} f_{\pm}' + \left( \varepsilon^{2} \mp |\varepsilon| \bar{t} - \frac{m^{2}}{\rho^{2}} \right) f_{\pm}^{\blank} = 0,
    \end{equation}
    We may therefore immediately write down the general solutions
    \begin{equation}
        f_{+} = 2\beta J_{m}(\kappa_{-} \rho), \qquad f_{-} = 2\alpha J_{m}(\kappa_{+} \rho),
    \end{equation}
    where $\kappa_{\pm} = (\varepsilon^{2} \pm |\varepsilon|\bar{t})^{1/2}$.
    
    The first set of spinor components are acquired via $\phi_{1\tau} = (f_{+} + f_{-})/2$ and $\phi_{3\tau} = \text{sgn}(\varepsilon) (f_{+} - f_{-})/2$,
    \begin{equation}
    \begin{split}
        \phi_{1\tau}(\rho) &= \alpha J_{m}(\kappa_{+} \rho) + \beta J_{m}(\kappa_{-} \rho),
        \\
        \phi_{3\tau}(\rho) &= \text{sgn}(\varepsilon) \left[ \alpha J_{m}(\kappa_{+} \rho) + \beta J_{m}(\kappa_{-} \rho) \right].
        \label{Bare_spinor_ABp}
    \end{split}
    \end{equation}
    To obtain the final two spinor components, we substitute Eq.\ref{Bare_spinor_ABp} in Eqs. (\ref{Bare_ODE_A}) and (\ref{Bare_ODE_Bp}), making use of the identity
    \begin{equation}
    \begin{split}
        J_{m}'(x) \pm \frac{m}{x} J_{m}^{\blank}(x) &= \pm J_{m \mp 1}^{\blank}(x),
    \end{split}
    \end{equation}
    to find
    \begin{equation}
    \begin{split}
        \phi_{2\tau}(\rho) &= \frac{1}{\varepsilon} \left[ \alpha \kappa_{+} J_{m+1}(\kappa_{+} \rho) + \beta \kappa_{-} J_{m+1}(\kappa_{-} \rho) \right],
        \\
        \phi_{4\tau}(\rho) &= \frac{1}{|\varepsilon|} \left[ \alpha \kappa_{+} J_{m-1}(\kappa_{+} \rho) - \beta \kappa_{-} J_{m-1}(\kappa_{-} \rho) \right].
        \label{Bare_spinor_BAp}
    \end{split}
    \end{equation}
    With eqs. \ref{Bare_spinor_ABp} and \ref{Bare_spinor_BAp}, the infinite mass boundary condition yields the following matrix problem
    \begin{equation}
    \begin{gathered}
        \mathcal{C}_{\tau} \begin{pmatrix}
            \alpha \\
            \beta
        \end{pmatrix}
        =
        \mathbf{0},
        \qquad
        \mathcal{C}_{\tau} = \begin{pmatrix}
            \mathcal{C}_{\tau,++} & -\mathcal{C}_{\tau,--} \\
            \mathcal{C}_{\tau,+-} & -\mathcal{C}_{\tau,-+}
        \end{pmatrix}
        \\
        \begin{split}
            \mathcal{C}_{\tau,\mu\nu} = &\frac{\kappa_{\mu}}{|\varepsilon|} \Big[ J_{m-1}(\kappa_{\mu}) - \nu\tau \text{sgn}(\varepsilon) J_{m+1}(\kappa_{\mu}) \Big]
            \\
            &+ \nu J_{m}(\kappa_{\mu}) (1 + \nu\tau \text{sgn}(\varepsilon)).
        \end{split}
    \end{gathered}
    \end{equation}
    By solving the transcendental equation in $\varepsilon$ generated by $\text{Det}(\mathcal{C}_{\tau}) = 0$, we obtain the energy levels for the bare BLG QD.

    \subsection{Proximitized Bilayer Graphene Quantum Dot with Out-of-Plane Electromagnetic Fields}

    When including electromagnetic fields and accounting for spin-valley SOC, we can combine Eq. (\ref{Full_ODE_B}) with Eq. (\ref{Full_ODE_A}) and Eq. (\ref{Full_ODE_Ap}) with Eq. (\ref{Full_ODE_Bp}). Doing so, we acquire two second-order ODEs akin to those we found for the bare BLG QD that are almost related by exchange of $\phi_{1} \leftrightarrow \phi_{3}$,
    \begin{widetext}
        \begin{subequations}
        \begin{align}
            \left[ \frac{d^{2}}{d\rho^{2}} + \frac{1}{\rho} \frac{d}{d\rho} + \left( \varepsilon_{s}^{\blank} - \tau \frac{\mathcal{U}}{2} - s \bar{\lambda}_{\text{sv}}^{\blank} \delta_{1,\tau}^{\blank} \right)^{2} - \frac{m^{2}}{\rho^{2}} - 2(m+1)\mathcal{B} - \mathcal{B}^{2}\rho^{2} \right] \phi_{1s\tau}^{\blank} &= \left( \varepsilon_{s}^{\blank} - \tau \frac{\mathcal{U}}{2} - s \bar{\lambda}_{\text{sv}}^{\blank} \delta_{1,\tau}^{\blank} \right) \bar{t} \phi_{3s\tau}^{\blank},
            \\
            \left[ \frac{d^{2}}{d\rho^{2}} + \frac{1}{\rho} \frac{d}{d\rho} + \left( \varepsilon_{s}^{\blank} + \tau \frac{\mathcal{U}}{2} + s \bar{\lambda}_{\text{sv}}^{\blank} \delta_{-1,\tau}^{\blank} \right)^{2} - \frac{m^{2}}{\rho^{2}} - 2(m-1)\mathcal{B} - \mathcal{B}^{2}\rho^{2} \right] \phi_{3s\tau}^{\blank} &= \left( \varepsilon_{s}^{\blank} + \tau \frac{\mathcal{U}}{2} + s \bar{\lambda}_{\text{sv}}^{\blank} \delta_{-1,\tau}^{\blank} \right) \bar{t} \phi_{1s\tau}^{\blank}.
        \end{align}
        \end{subequations}
        Whilst these ODEs are not related exactly by $\phi_{1} \leftrightarrow \phi_{3}$, we may rewrite the pair of ODEs as a matrix problem,
        \begin{equation}
        \begin{gathered}
            \begin{pmatrix}
                \hat{\mathcal{O}} \phi_{1s\tau}^{\blank} \\
                \hat{\mathcal{O}} \phi_{3s\tau}^{\blank}
            \end{pmatrix}
            = \mathcal{M}_{\tau} \begin{pmatrix}
                \phi_{1s\tau}^{\blank} \\
                \phi_{3s\tau}^{\blank}
            \end{pmatrix},
            \qquad
            \hat{\mathcal{O}} = \frac{d^{2}}{d\rho^{2}} + \frac{1}{\rho} \frac{d}{d\rho} - \frac{m^{2}}{\rho^{2}} - 2m \mathcal{B} - \mathcal{B}^{2} \rho^{2} + \varepsilon_{s}^{2} + \frac{\mathcal{U}^{2}}{4},
            \\
            \mathcal{M}_{\tau} = \begin{pmatrix}
                2\mathcal{B} + \tau \mathcal{U} \varepsilon_{s}^{\blank} - \bar{\lambda}_{\text{sv}}^{\blank} (\bar{\lambda}_{\text{sv}}^{\blank} - 2 s \varepsilon_{s}^{-}) \delta_{1,\tau}^{\blank} & \bar{t} \left( \varepsilon_{s}^{\blank} - \tau \frac{\mathcal{U}}{2} - s \bar{\lambda}_{\text{sv}}^{\blank} \delta_{1,\tau} \right) \\
                \bar{t} \left( \varepsilon_{s}^{\blank} + \tau \frac{\mathcal{U}}{2} + s \bar{\lambda}_{\text{sv}}^{\blank} \delta_{-1,\tau}^{\blank} \right) & -2\mathcal{B} - \tau \mathcal{U} \varepsilon_{s}^{\blank} - \bar{\lambda}_{\text{sv}}^{\blank} (\bar{\lambda}_{\text{sv}}^{\blank} + 2 s \varepsilon_{s}^{-}) \delta_{-1,\tau}^{\blank}
            \end{pmatrix},
        \end{gathered}
        \end{equation}
    where the matrix $\mathcal{M}_{\tau}$ contains the mixing terms (off-diagonal) and differences (diagonal) between the two ODEs within the valley $\tau$. We may diagonalise $\mathcal{M}_{\tau}$ by using the matrix
    \begin{equation}
        \mathcal{A}_{\tau}^{\blank} = \begin{pmatrix}
            2\mathcal{B} + \tau \mathcal{U} \varepsilon_{s}^{\blank} + \mu_{-,\tau}^{\blank} + \bar{\lambda}_{\text{sv}}^{\blank} (\bar{\lambda}_{\text{sv}}^{\blank} + 2 s \varepsilon_{s}^{-}) \delta_{-1,\tau}^{\blank} & 2\mathcal{B} + \tau \mathcal{U} \varepsilon_{s}^{\blank} + \mu_{+,\tau}^{\blank} + \bar{\lambda}_{\text{sv}}^{\blank} (\bar{\lambda}_{\text{sv}}^{\blank} + 2 s \varepsilon_{s}^{-}) \delta_{-1,\tau}^{\blank} \\
            \bar{t} \left( \varepsilon_{s}^{\blank} + \tau \frac{\mathcal{U}}{2} + s \bar{\lambda}_{\text{sv}}^{\blank} \delta_{-1,\tau}^{\blank} \right) & \bar{t} \left( \varepsilon_{s}^{\blank} + \tau \frac{\mathcal{U}}{2} + s \bar{\lambda}_{\text{sv}}^{\blank} \delta_{-1,\tau} \right)
        \end{pmatrix},
    \end{equation}
    such that $\text{diag}(\mu_{-,\tau},\mu_{+,\tau}) = \mathcal{A}_{\tau}^{-1} \mathcal{M}_{\tau} \mathcal{A}_{\tau}$ contains the eigenvalues,
    \begin{equation}
        \mu_{\pm,\tau}^{\blank} = \tau ( s \bar{\lambda}_{\text{sv}}^{\blank} \varepsilon_{s}^{-} \pm \Lambda_{s,\tau}^{\blank} ) - \frac{\bar{\lambda}_{\text{sv}}^{2}}{2},
        \qquad
        \Lambda_{s,\tau}^{\blank} = \sqrt{\left( 2\mathcal{B} + \tau \mathcal{U} \varepsilon_{s}^{\blank} + s \bar{\lambda}_{\text{sv}}^{\blank} \varepsilon_{s}^{-} - \tau \frac{\bar{\lambda}_{\text{sv}}^{2}}{2} \right)^{2} + \varepsilon_{s}^{+} (\varepsilon_{s}^{-} - \tau s \bar{\lambda}_{\text{sv}}^{\blank}) \bar{t}^{2}}.
    \end{equation}
    We may then use $\mathcal{A}_{\tau}$ to define a basis transformation acting upon the vector $(\phi_{As},\phi_{B's})^{\text{T}}$, which allows us to obtain a set of decoupled second-order ODEs
    \begin{equation}
        \begin{pmatrix}
            \hat{\mathcal{O}} \mathcal{G}_{s\tau}^{-} \\
            \hat{\mathcal{O}} \mathcal{G}_{s\tau}^{+}
        \end{pmatrix}
        = \begin{pmatrix}
            \mu_{-,\tau}^{\blank} & 0 \\
            0 & \mu_{+,\tau}^{\blank}
        \end{pmatrix}
        \begin{pmatrix}
            \mathcal{G}_{s\tau}^{-} \\
            \mathcal{G}_{s\tau}^{+}
        \end{pmatrix},
        \qquad
        \begin{pmatrix}
            -\mathcal{G}_{s K}^{-} \\
            \mathcal{G}_{s K}^{+}
        \end{pmatrix}
        = 2 \bar{t} \left( \varepsilon_{s}^{\blank} + \tau \frac{\mathcal{U}}{2} + s \bar{\lambda}_{\text{sv}}^{\blank} \delta_{-1,\tau} \right) \Lambda_{s,\tau}^{\blank} \, \mathcal{A}_{K}^{-1}
        \begin{pmatrix}
            \phi_{As}^{\blank} \\
            \phi_{B's}^{\blank}
        \end{pmatrix},
    \label{Decoupled_ODEs_definition}
    \end{equation}
    where the basis transformation takes the form
    \begin{equation}
        2 \bar{t} \left( \varepsilon_{s}^{\blank} + \tau \frac{\mathcal{U}}{2} + s \bar{\lambda}_{\text{sv}}^{\blank} \delta_{-1,\tau} \right) \Lambda_{s,\tau}^{\blank} \, \mathcal{A}_{\tau}^{-1} = \tau \begin{pmatrix}
            - \bar{t} \left( \varepsilon_{s}^{\blank} + \tau \frac{\mathcal{U}}{2} + s \bar{\lambda}_{\text{sv}}^{\blank} \delta_{-1,\tau}^{\blank} \right) & 2\mathcal{B} + \tau \mathcal{U} \varepsilon + \tau \mu_{\tau,\tau}^{\blank} \\
            \bar{t} \left( \varepsilon_{s}^{\blank} + \tau \frac{\mathcal{U}}{2} + s \bar{\lambda}_{\text{sv}}^{\blank} \delta_{-1,\tau}^{\blank} \right) & -2\mathcal{B} - \tau \mathcal{U} \varepsilon - \tau \mu_{-\tau,\tau}^{\blank}
        \end{pmatrix}.
        \label{Decoupled_ODEs_basis_transformation}
    \end{equation}
    \end{widetext}
    
    We next write the ODEs explicitly as
    \begin{equation}
        \bigg[ \! \frac{d^{2}}{d\rho^{2}} \! + \! \frac{1}{\rho} \frac{d}{d\rho} \! - \! \frac{m^{2}}{\rho^{2}} \! - \! 2m \mathcal{B} \! - \! \mathcal{B}^{2} \rho^{2} \! \bigg] \mathcal{G}_{s,\tau}^{\pm} = \Gamma_{s,\tau}^{\pm} \mathcal{G}_{s,\tau}^{\pm},
        \label{Decoupled_ODEs_clear}
    \end{equation}
    where $\Gamma_{s,\tau}^{\pm} = \mu_{\pm,\tau}^{\blank} - \varepsilon_{s}^{2} - \mathcal{U}^{2}/4$. To recover the spinor components, we may trivially reconstruct $\phi_{3s\tau}$ via
    \begin{equation}
        \phi_{3s\tau} = \frac{\mathcal{G}_{s,\tau}^{+} - \mathcal{G}_{s,\tau}^{-}}{2\Lambda_{s,K}}.
    \end{equation}
    Finally, we implement the same ansatz as Ref. \cite{daCosta2014}, $\mathcal{G}_{s,\tau}^{\pm}(\rho) = \rho^{|m|} e^{-\mathcal{B}\rho^{2}/2} f_{s,\tau}^{\pm}(\rho^{2})$, to reduce the ODEs in Eq. (\ref{Decoupled_ODEs_clear}) to the confluent hypergeometric differential equation ($z = \mathcal{B} \rho^{2}$),
    \begin{equation}
    \begin{split}
        z \frac{d^{2}f_{s,\tau}^{\pm}}{dz^{2}} &+ (|m|+1-z) \frac{d f_{s,\tau}^{\pm}}{dz}
        \\
        &\!\!\!\!- \left( \frac{|m|+m+1}{2} + \frac{\Gamma_{s,\tau}^{\pm}}{4\mathcal{B}} \right) f_{s,\tau}^{\pm} = 0.
        \label{conf_hyp_ODE}
    \end{split}
    \end{equation}
    Of the two solutions to this ODE, we shall discard the confluent hypergeometric functions of the second kind as these will yield diverging wavefunctions at the origin \cite{GradshteynRhyzhik}. We therefore identify the general solutions of Eq. (\ref{conf_hyp_ODE})
    \begin{equation}
    \begin{split}
        f_{s,\tau}^{+}(z) &= 2\alpha F(A_{s,\tau}^{+},|m|+1;z),
        \\
        f_{s,\tau}^{-}(z) &= 2\beta F(A_{s,\tau}^{-},|m|+1;z),
    \end{split}
    \end{equation}
    with
    \begin{equation}
        A_{s,\tau}^{\pm} = \frac{|m|+m+1}{2} + \frac{\Gamma_{s,\tau}^{\pm}}{4\mathcal{B}},
    \end{equation}
    where $\alpha$ and $\beta$ are constants of integration.
    
    We may now acquire $\phi_{1s\tau}$ and $\phi_{3s\tau}$ via the basis transformation defined in Eqs. (\ref{Decoupled_ODEs_definition}) and (\ref{Decoupled_ODEs_basis_transformation}) through appropriate linear combinations of the $\mathcal{G}_{s,\tau}^{\pm}$ written in terms of confluent hypergeometric functions. The last two spinor components, $\phi_{2s\tau}$ and $\phi_{4s\tau}$, can then be acquired by substituting the expressions for $\phi_{1s\tau}$ and $\phi_{3s\tau}$ into Eqs. (\ref{Full_ODE_A}) and (\ref{Full_ODE_Bp}), respectively. Furthermore, in obtaining the final two spinor components, we make use of the following identity \cite{GradshteynRhyzhik},
    \begin{equation}
        \frac{d}{dx} F(a,b;x) = \frac{a}{b} F(a+1,b+1;x).
    \end{equation}
    Finally, upon introducing one last piece of notation,
    \begin{equation}
    \begin{gathered}
        \Upsilon_{s,\tau}^{\pm} = 2\mathcal{B} + s \bar{\lambda}_{\text{sv}}^{\blank} \varepsilon_{s}^{-} + \tau \left( \mathcal{U} \varepsilon_{s}^{\blank} - \frac{\bar{\lambda}_{\text{sv}}^{2}}{2} \pm \Lambda_{s,\tau}^{\blank} \right),
        \\
        F_{s,\tau}^{\pm}(\rho) = F(A_{s,\tau}^{\pm},|m|+1;\mathcal{B}\rho^{2})
        \\
        \widetilde{F}_{s,\tau}^{\pm}(\rho) = F(A_{s,\tau}^{\pm}+1,|m|+2;\mathcal{B}\rho^{2})
    \end{gathered}
    \end{equation}
    we may write the exact spinor components for this system as,
    \begin{widetext}
        \begin{subequations}
        \begin{align}
            \phi_{1s\tau}(\rho) &= \frac{\rho^{|m|} e^{-\mathcal{B}\rho^{2}/2}}{\left( \varepsilon_{s}^{\blank} + \tau \frac{\mathcal{U}}{2} + s \bar{\lambda}_{\text{sv}}^{\blank} \delta_{-1,\tau}^{\blank} \right) \bar{t}\Lambda_{s,\tau}} \left[ \alpha \Upsilon_{s,\tau}^{+} F_{s,\tau}^{+}(\rho) - \beta \Upsilon_{s,\tau}^{-} F_{s,\tau}^{-}(\rho) \right],
            \\
            \begin{split}
                \phi_{2s\tau}(\rho) &= -\frac{\rho^{|m|-1} e^{-\mathcal{B}\rho^{2}/2}}{\varepsilon_{s}^{+} (\varepsilon_{s}^{-} - \tau s \bar{\lambda}_{\text{sv}}) \bar{t} \Lambda_{s,\tau}} \bigg[ (|m|-m-2\mathcal{B}\rho^{2}) \left\{ \alpha \Upsilon_{s,\tau}^{+} F_{s,\tau}^{+}(\rho) - \beta \Upsilon_{s,\tau}^{-} F_{s,\tau}^{-}(\rho) \right\} 
                \\
                 &\qquad\qquad\qquad\qquad\qquad\qquad\qquad\qquad + \frac{2\mathcal{B}\rho^{2}}{|m|+1} \left\{ \alpha \Upsilon_{s,\tau}^{+} A_{s,\tau}^{+} \widetilde{F}_{s,\tau}^{+}(\rho) - \beta \Upsilon_{s,\tau}^{-} A_{s,\tau}^{-} \widetilde{F}_{s,\tau}^{-}(\rho) \right\} \bigg],
            \end{split}
            \\
            \phi_{3s\tau}(\rho) &= \frac{\rho^{|m|} e^{-\mathcal{B}\rho^{2}/2}}{\Lambda_{s,\tau}} \left[ \alpha F_{s,\tau}^{+}(\rho) - \beta F_{s,\tau}^{-}(\rho) \right],
            \\
            \begin{split}
                \phi_{4s\tau}(\rho) &= -\frac{\rho^{|m|-1} e^{-\mathcal{B}\rho^{2}/2}}{\left( \varepsilon_{s}^{\blank} + \tau \frac{\mathcal{U}}{2} + s \bar{\lambda}_{\text{sv}}^{\blank} \delta_{-1,\tau}^{\blank} \right) \Lambda_{s,\tau}} \bigg[ (|m|+m) \left\{ \alpha F_{s,\tau}^{+}(\rho) - \beta F_{s,\tau}^{-}(\rho) \right\} 
                \\
                 &\qquad\qquad\qquad\qquad\qquad\qquad\qquad\qquad +\frac{2\mathcal{B}\rho^{2}}{|m|+1} \left\{ \alpha A_{s,\tau}^{+} \widetilde{F}_{s,\tau}^{+}(\rho) - \beta A_{s,\tau}^{-} \widetilde{F}_{s,\tau}^{-}(\rho) \right\} \bigg].
            \end{split}
        \end{align}
        \label{Full_spninor_components}%
        \end{subequations}
    \end{widetext}

    \bibliography{References}

\end{document}